\documentclass[
  aps,
  prx,
  longbibliography,
  reprint,
  superscriptaddress,
  nofootinbib
]{revtex4-2}

\usepackage{amsmath}
\usepackage{amssymb}
\usepackage{bm}
\usepackage{graphicx}
\usepackage{microtype}
\usepackage{booktabs}
\usepackage{algpseudocode}
\usepackage{placeins}
\newcounter{smalgorithm}
\renewcommand{\thesmalgorithm}{\arabic{smalgorithm}}
\usepackage[colorlinks=true, citecolor=blue, linkcolor=blue, urlcolor=blue]{hyperref}

\newcommand{\ket}[1]{\lvert #1\rangle}
\newcommand{\bra}[1]{\langle #1\rvert}
\newcommand{\braket}[2]{\langle #1\vert #2\rangle}

\begin{document}

\title{Fast and Scalable Generation of GHZ States via Machine Learning}
\author{Zekai Wen}
\email[]{wenzj24@mails.tsinghua.edu.cn}
\affiliation{State Key Laboratory of Low-Dimensional Quantum Physics, Department of Physics, Tsinghua University, Beijing 100084, China}

\author{Yong-Chun Liu}
\email[]{ycliu@tsinghua.edu.cn}
\affiliation{State Key Laboratory of Low-Dimensional Quantum Physics, Department of Physics, Tsinghua University, Beijing 100084, China}
\affiliation{Frontier Science Center for Quantum Information, Beijing 100084, China}

\date{\today}

\begin{abstract}
The Greenberger-Horne-Zeilinger (GHZ) state possesses unique quantum entanglement properties
and holds great potential for the development of quantum information science and quantum metrology.
Existing preparation methods, however, are generally slow, lack scalability, or have limited experimental feasibility.
Here we propose a machine-learning framework for the fast and scalable generation of GHZ states.
Using a single trained model, we generate smooth, continuous control protocols that prepare GHZ states with near-unit fidelity across a wide range of system sizes.
Our analysis reveals strongly nonadiabatic dynamics and a three-stage mechanism of critical stretching, nonadiabatic transport, and terminal capture.
We further identify a smooth, low-dimensional control manifold and demonstrate robust zero-shot extrapolation to larger system sizes.
This work highlights the potential of machine learning in quantum optimal control,
providing an efficient new pathway for the large-scale, fast preparation of many-body entangled states.
\end{abstract}

\maketitle
\raggedbottom
\renewcommand{\topfraction}{0.95}
\renewcommand{\dbltopfraction}{0.95}
\renewcommand{\textfraction}{0.05}
\renewcommand{\floatpagefraction}{0.75}
\setcounter{topnumber}{4}
\setcounter{totalnumber}{6}

\section{Introduction}
\label{sec:introduction}

Quantum entanglement is a foundational resource for quantum information science~\cite{zhao2004,knill2005,mirrahimi2014} and quantum metrology~\cite{munro2002,giovannetti2004,degen2017,pezze2018}. 
As a maximally entangled many-body state~\cite{bollinger1996,leibfried2004}, the Greenberger--Horne--Zeilinger (GHZ) state~\cite{greenberger1990}, 
also a quintessential Schr\"{o}dinger-cat state~\cite{schrodinger1935}, has attracted sustained attention. 
Beyond its fundamental importance in revealing macroscopic quantum effects and quantum nonlocality~\cite{mermin1990}, 
the GHZ state can achieve Heisenberg-limited measurement precision~\cite{bollinger1996,leibfried2004}, 
surpassing even the optimal performance of spin-squeezed states~\cite{kitagawa1993,wineland1994,sorensen2001,jin2009,liu2011,ma2011,shen2013,zhang2014,huang2021,hu2023,huang2023,bornet2023,law2001,strobel2014,muessel2015,sorelli2019,zhang2024}. 
Driven by these unique properties, numerous experimental efforts have been devoted to generating GHZ states across diverse physical platforms, 
including superconducting circuits~\cite{dicarlo2010,song2017,song2019}, 
trapped ions~\cite{sackett2000,monz2011}, lattice spin systems~\cite{zhang2026}, and Rydberg atom arrays~\cite{omran2019}.

Despite their immense potential, generating macroscopic GHZ states still faces significant fundamental and practical bottlenecks. 
Conventional approaches, such as one-axis twisting (OAT)~\cite{kitagawa1993} and adiabatic evolution~\cite{roland2002,caneva2008,caneva2008dynamical,wu2015}, 
can be prohibitively slow, leaving them vulnerable to decoherence. 
Even fast quasiadiabatic (FAQUAD)~\cite{martinez2015faquad,koch2022,duncan2025} schemes remain constrained by the minimum energy gap~\cite{caneva2011speed,jansen2007}. 
While shortcuts to adiabaticity (STA) address the speed issue, 
exact STA shifts the difficulty to counterdiabatic driving terms that can involve complex multibody interactions whose implementation complexity grows with system size~\cite{campbell2015,hatomura2018,sels2017,gangopadhay2025}. 
A fundamentally different strategy, quantum optimal control (QOC)~\cite{Dalessandro2007}, 
embraces rather than suppresses nonadiabatic transitions~\cite{innocenti2020}, 
treating them as resources to approach the quantum speed limit (QSL)~\cite{mandelstam1945,margolus1998,levitin2009,caneva2009}. 
However, traditional algorithms, such as GRadient Ascent Pulse Engineering (GRAPE)~\cite{khaneja2005} and Chopped RAndom Basis (CRAB)~\cite{caneva2011crab,muller2022,doria2011}, 
as well as recent machine-learning approaches like deep reinforcement learning (DRL)~\cite{chen2019,zhang2019,qiu2022,xu2025,yu2026} and dynamic-control neural networks (DCNN)~\cite{mao2024}, 
have largely focused on optimizing selected system sizes individually, offering limited cross-size scalability.
Consequently, discovering a single continuous and interpretable control family that works across system sizes remains largely unexplored.

In this work, we introduce a machine-learning framework centered on an amortized neural optimal controller (ANOC) for the fast and scalable preparation of GHZ states.
By fast we mean that preparation is completed within a time following the QSL scaling~\cite{caneva2011speed}.
By scalable we mean that, rather than optimizing each system size separately, ANOC learns a shared cross-size control manifold in a single training run.
The trained controller directly generates smooth, continuous control fields for every $N=10,\ldots,2000$, achieving near-unit GHZ fidelity.
Furthermore, it retains Heisenberg-limited (HL) metrological sensitivity under zero-shot extrapolation well beyond the training range.
On the interpretability side, we provide evidence that the learned protocols are strongly nonadiabatic and actively exploit multilevel interference.
Phase-space analysis reveals a physical picture of critical stretching, nonadiabatic transport, and terminal capture,
while principal component analysis quantifies the low-dimensional structure of the learned cross-size control manifold.
Our work opens a new route toward machine-learning-assisted quantum control and the fast, scalable, and physically interpretable preparation of many-body entangled states.

\section{Methods}
\label{sec:methods}
\label{sec:controller}

\subsection{Physical model}
\label{sec:model}
\begin{figure*}[!tp]
\centering
\includegraphics[width=\textwidth]{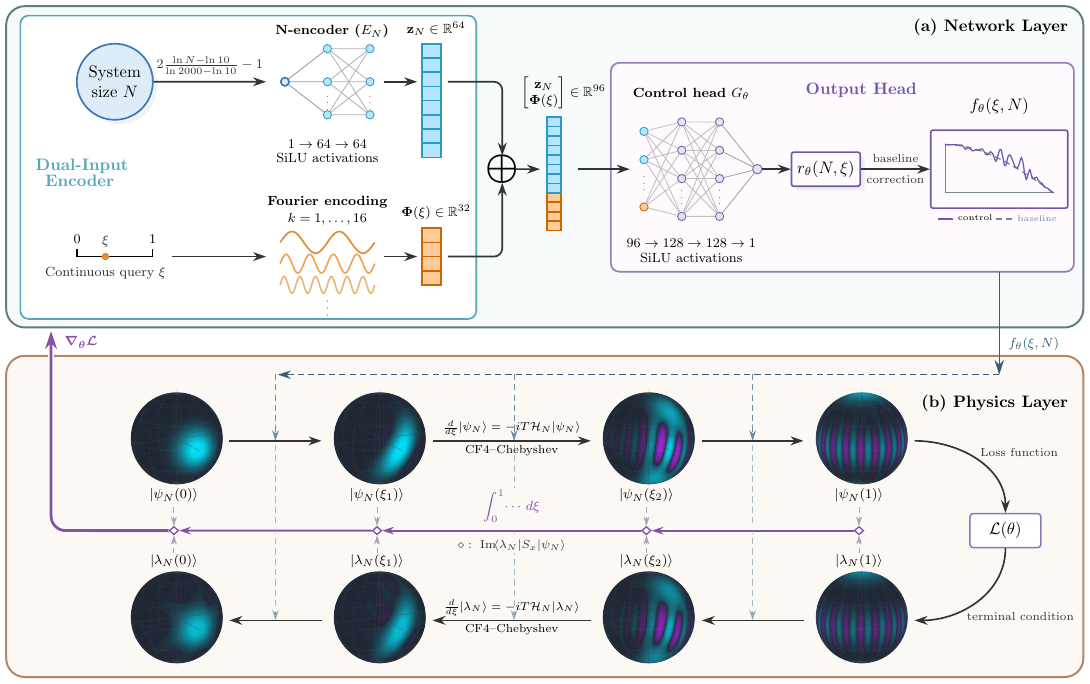}
\caption{(Color online) ANOC framework.
(a) \emph{Network Layer}: all preceding weights use Xavier initialization~\cite{glorot2010}, with zero biases; the final layer is initialized to zero.
(b) \emph{Physics Layer}: Spin-Wigner snapshots for $N=20$ are shown at
$\xi=0,0.08,0.45,1$; cyan (purple) denotes positive (negative) values.
Costates (lower branch) are normalized for visualization.}
\label{fig:architecture}
\end{figure*}

We consider the Lipkin--Meshkov--Glick (LMG) model $H_N(t) = -\frac{J}{N} S_z^2 - \Omega(t) S_x$ widely employed in cavity-QED~\cite{morrison2008}, Bose--Einstein condensates~\cite{micheli2003}, and bosonic Josephson junctions~\cite{hatomura2018}.
It is the all-to-all limit of the power-law Ising model, where $S_\mu=\frac{1}{2}\sum_{i=1}^{N}\sigma_\mu^{(i)}$.
Introducing the dimensionless control $f(t)=\Omega(t)/J$ and time $\tau=Jt$, the Hamiltonian becomes
\begin{equation}
\mathcal{H}_N(\tau) = -\frac{S_z^2}{N} - f(\tau) S_x,
\label{eq:lmg_dimensionless}
\end{equation}
where $f=1$ is the critical point of a second-order quantum phase transition in the thermodynamic limit~\cite{dusuel2004}.
The associated critical slowing down restricts the preparation speed of adiabatic methods~\cite{caneva2008}.
Our initial state is the spin-coherent state $|\psi(0)\rangle=|+x\rangle^{\otimes N}$, with the control field set initially to $f(0)=1$ and finally to $f(T)=0$.
To reflect realistic hardware power constraints and prevent artificial acceleration via unbounded energy injection, the control field is restricted to $0 \le f(\tau) \le 1$.

The permutation symmetry reduces the dynamics to the $(N+1)$ dimensional Dicke subspace.
The $x$-parity $\Pi_x=\exp[i\pi(j-S_x)]$ commutes with $\mathcal{H}_N$, confining the evolution to the even-parity sector of dimension $d_N=\lfloor N/2\rfloor+1$.
Our target state is the ground state of the $f=0$ Hamiltonian within the even-parity sector,
namely the GHZ state
$\ket{\mathrm{GHZ}_z^+} = (\ket{j,+j}_z+\ket{j,-j}_z)/\sqrt{2}$, with $j=N/2$,
whose quality is quantified by the GHZ fidelity
$\mathcal{F}=|\langle\mathrm{GHZ}_z^+|\psi(T)\rangle|^2$
and the $z$-axis quantum Fisher information (QFI) $F_Q^{(z)}$. For pure states, $F_Q^{(z)}=4\left(\langle S_z^2\rangle-\langle S_z\rangle^2\right)$.
Fixing the encoding generator to $S_z$ eliminates post hoc rotation otherwise required to align the state with its optimal sensing axis, providing a more direct and experimentally relevant performance measure.
A Lie-algebraic analysis~\cite{Ramakrishna1995,Dalessandro2007}, detailed in Appendix~\ref{app:model}, establishes operator controllability within the even-parity sector and guarantees that a connecting control field exists.
This existence theorem is non-constructive, motivating us to develop the ANOC framework below for constructing high-fidelity protocols under finite amplitude and duration constraints.

Figure~\ref{fig:architecture} summarizes our framework. The Network Layer parameterizes the family of control fields, while the Physics Layer propagates, evaluates, and computes gradients for updating parameters.

\subsection{Network layer}

We represent the control field as $f_\theta(\xi,N)$, 
where $\xi=\tau/T \in [0,1]$ is the normalized time and the shared parameters $\theta$ encode
correlations among control solutions across $N \in [10,2000]$, thereby amortizing the optimization over the entire family of LMG systems.
To compress this two-decade span of particle numbers, we map $N$ to the log-rescaled coordinate $x_N=2(\ln N-\ln10)/(\ln2000-\ln10)-1$ and feed it into an $N$-encoder $\mathbf z_N=E_N(x_N)\in\mathbb R^{64}$ implemented as a two-layer multilayer perceptron (MLP).
The normalized time $\xi$ enters through Fourier features
$\Phi(\xi)=(\sin 2\pi k\xi,\cos 2\pi k\xi)_{k=1}^{16} \in\mathbb R^{32}$,
providing limited bandwidth while guaranteeing smoothness and continuity.
The concatenated latent representation $[\mathbf{z}_{N},\Phi(\xi)]\in\mathbb{R}^{96}$ is then mapped by a three-layer MLP $G_\theta$ to a raw scalar correction $r_\theta(N,\xi)=G_\theta([\mathbf{z}_{N},\Phi(\xi)])$ at each instant $\xi$.
Rather than imposing control constraints through soft penalty terms, we embed them into the output architecture by setting $q_\theta=\sigma[\operatorname{logit}(\xi)+r_\theta]$ and $f_\theta=\cos(\pi q_\theta/2)$,
where $\sigma(x) = 1/(1 + e^{-x})$ is the logistic sigmoid and $\text{logit}(x) = \ln\left({x}/{(1-x)}\right)$ its inverse function.
Under such output design, the endpoints are enforced exactly: 
$f_\theta(0,N)=1$, $f_\theta(1,N)=0$, and $0\le f_\theta(\xi,N)\le1$ for every network output.
At initialization ($r_\theta\equiv0$), the network reproduces exactly the baseline function
$f_{\rm b}(\xi)=\cos(\pi\xi/2)$.

During training, all system sizes contribute to a common objective and update the shared weights $\theta$.
After training, we keep these weights frozen and generate a waveform by supplying $N$ and querying $\xi$.
The physical pulse is then $\Omega(t)=Jf_\theta(Jt/T(N),N)$ for $0\leq t\leq T(N)/J$ without further optimization.

\subsection{Physics layer}

\begin{figure}[!tbp]
\centering
\includegraphics[width=\columnwidth]{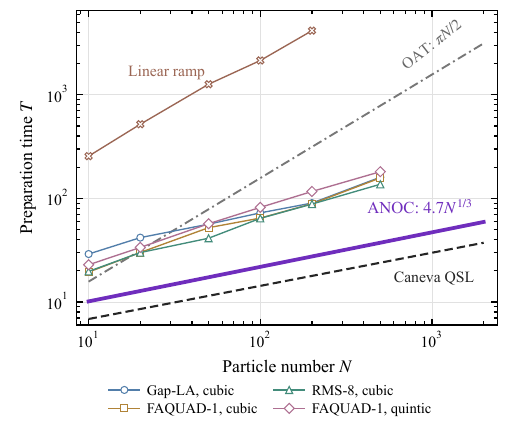}
\caption{(Color online) Preparation-time landscape for the LMG model.
The prescribed ANOC duration $T=4.7N^{1/3}$ is compared with pure OAT and the Caneva QSL reference~\cite{kitagawa1993,caneva2011speed}.
Symbols show the durations required to reach $\mathcal F=0.999$ with linear annealing and four spectrum-adapted adiabatic schedules.
The adiabatic evolutions start from the ground state at $f_i=10$ and end at $f=0$.
Cubic and quintic refer to the polynomial endpoint maps used for smoothing.
The reference protocols are defined in Appendix~\ref{app:time}.}
\label{fig:preparation_time_landscape_sm}
\end{figure}

For each system size, we propagate the state through the Schr\"odinger equation
\begin{equation}
\frac{d}{d\xi}\ket{\psi_N(\xi)}=iT(N)\!\left[\frac{S_z^2}{N}+f_\theta(\xi,N)S_x\right] \ket{\psi_N(\xi)},
\label{eq:normalized_schrodinger}
\end{equation}
where the duration $T(N)=aN^{1/3}$ is prescribed rather than learned.
In preliminary tests, we found that treating $T$ as either a network output or input created an asymmetry:
surplus time is cheap, while insufficient time is hard, causing fidelity optimization to shift toward large $T$,
whereas an explicit time penalty introduced competing gradients.
We therefore decouple the choice of $T$ from optimization tasks and fix $T(N)$ in advance according to the QSL scaling.
For the LMG model, previous work found $T_{\mathrm{QSL}}\Delta_{\min}\simeq\pi$~\cite{caneva2011speed}, where the minimum excitation gap obeys $\Delta_{\min}\propto N^{-1/3}$~\cite{dusuel2004,caneva2008}.
We finally choose $a=4.7$, for which $T(N)$ is approximately $1.5T_{\mathrm{QSL}}$ over the system sizes considered, providing a common $50\%$ margin for robust preparation across the full size range,
while remaining substantially shorter than adiabatic methods and pure OAT reference protocols, as seen in Fig.~\ref{fig:preparation_time_landscape_sm}.

Although both $\mathcal F$ and $F_Q^{(z)}$ are reported, only $\mathcal F$ enters the loss function, because for pure states in the even-parity sector,
\begin{equation}
\mathcal{F} \leq \frac{F_Q^{(z)}}{N^2} \leq
\mathcal{F} + (1-\mathcal{F})\left(1-\frac{2}{N}\right)^2,
\label{eq:qfi_fidelity_bound}
\end{equation}
derived in Appendix~\ref{app:qfi}.
This inequality has a simple physical interpretation.
Parity gives $\langle S_z\rangle=0$ and locks the relative phase between the two polar branches,
so $\mathcal F$ measures the population in the extremal Dicke pair $\ket{j,\pm j}_z$ while all remaining Dicke components still contribute nonnegatively to $\langle S_z^2\rangle$.
High GHZ fidelity therefore guarantees near-HL QFI, whereas high QFI alone can leave substantial population in near-polar leakage states unless $F_Q^{(z)}=N^2$ holds exactly.

We therefore take the loss for each size to be the negative log fidelity $\ell_N=-\ln \mathcal{F}_{N}$ and minimize its uniform average $\mathcal L(\theta)=|\mathcal N_{\mathrm{train}}|^{-1} \sum_{N\in\mathcal N_{\mathrm{train}}}\ell_N$
over the complete training set $\mathcal{N}_{\mathrm{train}}=\{10,11,\ldots,2000\}$.
We compute the gradient of the loss function using the continuous adjoint method.
The costate $\ket{\lambda_N(\xi)}$ obeys the same Schr\"odinger equation as $\ket{\psi_N(\xi)}$, integrated backward from the terminal condition
$\ket{\lambda_N(1)}=-\frac{\langle\mathrm{GHZ}_z^+|\psi_N(1)\rangle}{\mathcal{F}_{N}}\ket{\mathrm{GHZ}_z^+}$,
yielding the functional derivative
\begin{equation}
\frac{\delta\ell_N}{\delta f_\theta(\xi,N)} = -2T(N)\,\operatorname{Im} \bra{\lambda_N(\xi)}S_x\ket{\psi_N(\xi)}.
\label{eq:continuous_control_gradient}
\end{equation}
Applying the chain rule gives the network parameter gradient
$\nabla_\theta\mathcal{L}=\frac{1}{|\mathcal{N}_{\mathrm{train}}|}\sum_{N\in\mathcal{N}_{\mathrm{train}}}\int_0^1 \frac{\delta\ell_N}{\delta f_\theta}\nabla_\theta f_\theta(\xi,N)\,d\xi$,
where $\nabla_\theta f_\theta(\xi,N)$ is evaluated by automatic differentiation through the network layer.
Decoupling physical propagation from automatic differentiation avoids building a computation graph across all time steps, cutting both the memory and time cost of training.

Because the neural network itself contains only $33\,345$ trainable parameters, the computational burden of training resides almost entirely in propagating and differentiating $1991$ quantum trajectories at every full-batch update.
Near-unit fidelity demands high propagation accuracy, while thousands of training updates demand fast evolution and manageable memory use.
We meet both requirements by integrating Eq.~\eqref{eq:normalized_schrodinger} using a commutator-free fourth-order (CF4) Chebyshev propagator~\cite{alvermann2011,talezer1984}.
In the even-parity Dicke basis, $S_z^2$ is diagonal and $S_x$ is tridiagonal.
The three-term Chebyshev recurrence applies each matrix exponential through tridiagonal matrix-vector products, each with $\mathcal O(N)$ cost, giving a propagation cost of $\mathcal O(KMN)$, where $K$ is the number of time steps and $M$ is the Chebyshev truncation order.

Crucially, this fourth-order forward accuracy would be wasted if paired with a lower-order backward propagation or crude time quadrature, which would contaminate the gradient and force a much finer grid.
We therefore propagate the costate with the same CF4--Chebyshev scheme and integrate the gradient density at the shared time boundaries using composite Simpson quadrature.
Matching fourth-order accuracy across the forward state, backward costate, and time integral allows relatively coarse grids during optimization while holding the per-size compute and trajectory storage to $\mathcal O(KMN)$ work and $\mathcal O(KN)$ memory, with only $\mathcal O(N)$ auxiliary working vectors.
Full derivations, pseudocode, and time-to-accuracy benchmarks are presented in Appendices~\ref{app:forward} and \ref{app:adjoint}.

\label{sec:training}
We use a two-stage training protocol: $1000$ full-batch epochs of Adam~\cite{kingma2014adam} first bring the parameters into a high-fidelity region, after which $2000$ evaluations of L-BFGS~\cite{liu1989limited} refine the solution within the narrow and highly anisotropic local valley landscape [Fig.~\ref{fig:training_performance}(a)].
Appendix~\ref{app:training} details the training hyperparameters, ablation studies against standalone optimizers, and full Hessian spectral analyses.

\section{Results}
\label{sec:results}
\label{sec:performance}

\subsection{Preparation performance}

\begin{figure}[!htbp]
\centering
\includegraphics[width=\columnwidth]{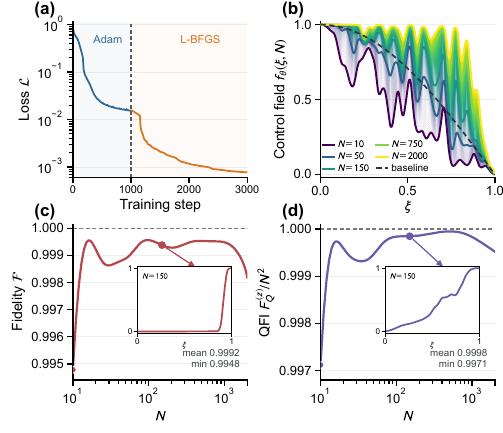}
\caption{(Color online) Training performance.
(a) Loss during the Adam and L-BFGS stages, separated by the vertical dashed line. Each training step is one full-batch loss-and-gradient evaluation.
(b) Learned control fields, with representative sizes highlighted and the cosine initialization dashed.
(c) Final GHZ fidelity $\mathcal{F}$ and (d) normalized $z$-axis QFI $F_Q^{(z)}/N^2$. Gray dashed lines: Heisenberg limit. Solid dots mark $N=150$, expanded in the insets.}
\label{fig:training_performance}
\end{figure}

Using a single trained controller for all $N=10,\ldots,2000$, we obtain a mean GHZ fidelity $\overline{\mathcal{F}}=0.9992$ and a mean $z$-axis QFI $\overline{F_Q^{(z)}/N^2}=0.9998$, with minima $0.9948$ and $0.9971$, both at $N=10$ [Figs.~\ref{fig:training_performance}(c) and \ref{fig:training_performance}(d)].
These near-unit values demonstrate high-fidelity GHZ preparation and Heisenberg-limited metrological sensitivity over the full training range, while the minima at $N=10$ indicate that small $N$ is where the shared model is most sensitive.
The control fields shown in Fig.~\ref{fig:training_performance}(b) form a structured family: their extrema, oscillations, and terminal descent evolve gradually with $N$.
This regularity suggests a common physical mechanism behind the protocols, which we examine through their excitation dynamics and phase-space evolution below.

\subsection{Physical mechanism}
\label{sec:dynamics}

\begin{figure}[!htbp]
\centering
\includegraphics[width=\columnwidth]{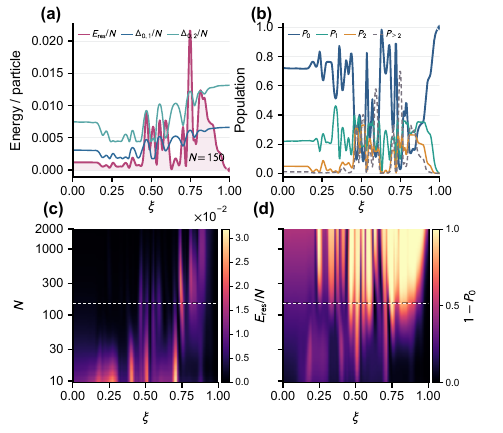}
\caption{(Color online) Spectral diagnostics of the nonadiabatic mechanism.
(a) Residual energy $E_{\mathrm{res}}/N$ and the first two excitation gaps $\Delta_{0,1}/N$ and $\Delta_{0,2}/N$ for $N=150$, all expressed per particle.
(b) Populations $P_0$, $P_1$, $P_2$, and $P_{>2}=1-P_0-P_1-P_2$.
(c) Residual energy per particle and (d) total excited-state population $1-P_0$ across the training range.
Dashed horizontal lines mark $N=150$.}
\label{fig:nonadiabatic_mechanism}
\end{figure}

We project the state onto the instantaneous eigenbasis of $\mathcal{H}_N(\xi)$,
$\mathcal{H}_N(\xi)\ket{E_k(\xi)}=E_k(\xi)\ket{E_k(\xi)}$, with $E_0\leq E_1\leq\cdots$.
We monitor the gaps $\Delta_{0,k}=E_k-E_0$, the residual energy $E_{\mathrm{res}}=\langle\psi_N|\mathcal{H}_N|\psi_N\rangle-E_0$, and the populations $P_k=|\langle E_k|\psi_N\rangle|^2$.
For $N=150$, the state repeatedly leaves the low-lying eigenstates between $\xi\approx0.4$ and $0.9$. $P_0$ falls as low as $0.028$, states above the second excited level carry up to $0.70$ of the population, and $E_{\mathrm{res}}$ reaches $1.77\,\Delta_{0,2}$ [Figs.~\ref{fig:nonadiabatic_mechanism}(a) and \ref{fig:nonadiabatic_mechanism}(b)].
Although the populations oscillate violently at intermediate times, the evolution ends with $P_0=0.9994$.
Our protocol therefore does not approximate adiabatic following. Instead, it actively exploits nonadiabatic excitations, generates substantial residual energy, and, through multilevel interference, refocuses the excited-state amplitudes onto the target ground state.
This excitation-refocusing mechanism persists across the entire size range.
The sharp vertical contours in the residual energy and excited population maps reveal that the principal transitions occur at nearly the same $\xi$ for most system sizes $N$, with both quantities returning close to zero at $\xi=1$ [Figs.~\ref{fig:nonadiabatic_mechanism}(c) and \ref{fig:nonadiabatic_mechanism}(d)].

The Spin-Wigner snapshots in Fig.~\ref{fig:architecture}(b) provide a complementary phase-space perspective.
At $\xi=0$, the state is a spin-coherent state centered on the $+x$ direction.
For a brief interval, the system remains near the critical point, where the state is sheared along the great circle in the $x$--$z$ plane, producing a spin-squeezed Gaussian.
Subsequently, the wave packet splits into two halves that migrate toward the north and south poles, while negative-valued regions emerge on the equator.
Finally, at $\xi=1$, the two wave packets are captured at the poles, and the equator carries the interference fringes characteristic of the GHZ state.
Taken together, the snapshots trace a three-stage physical picture: critical stretching, nonadiabatic transport, and terminal capture.
The additional phase-space views in Appendix~\ref{app:phase} show the same sequence at $N=20,50,150$, with finer interference fringes at larger sizes.

\subsection{Cross-size generalization}

\begin{figure}[!htbp]
\centering
\includegraphics[width=\columnwidth]{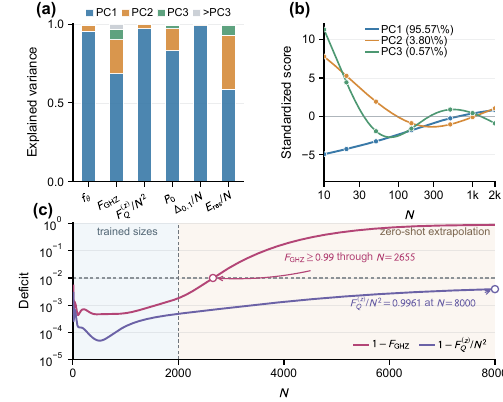}
\caption{(Color online) Cross-size structure and zero-shot extrapolation.
(a) Cross-size variance decomposed into the first three principal components and the residual beyond PC3, for the learned control and five diagnostic quantities; the gap and residual energy are normalized per particle.
(b) Standardized scores of the first three control-field components versus $N$.
(c) GHZ infidelity and normalized $z$-axis QFI deficit, evaluated without further training. The vertical dashed line marks the training boundary $N=2000$, and the horizontal dashed line marks $\mathcal{F}=0.99$.}
\label{fig:cross_size_generalization}
\end{figure}

The common timing in the spectral maps [Figs.~\ref{fig:nonadiabatic_mechanism}(c) and \ref{fig:nonadiabatic_mechanism}(d)] and the aligned extrema of the control fields [Fig.~\ref{fig:training_performance}(b)] provide qualitative evidence that the controller has learned a smooth, low-dimensional control manifold.
We quantify this structure by applying principal component analysis separately to each trajectory family.
For a quantity $X_N(\xi)$ sampled at the common time nodes $\xi_i$, we form the matrix $\widetilde X_{Ni}=X_N(\xi_i)-\langle X_N(\xi_i)\rangle_N$ without rescaling individual trajectories. With $\sigma_k$ its singular values, the explained-variance fractions are $\eta_k=\sigma_k^2/\sum_j\sigma_j^2$ and the variance outside the leading three components is $R_3=1-\sum_{k=1}^3\eta_k$.
The resulting $R_3$ is only $5.57\times10^{-4}$ for the control fields and remains below $3.24\times10^{-2}$ for all diagnostic quantities [Fig.~\ref{fig:cross_size_generalization}(a)].
The first three control-field scores vary smoothly with $N$ [Fig.~\ref{fig:cross_size_generalization}(b)].
Thus, a few principal components capture most of the cross-size variation in both the control fields and the strongly nonadiabatic trajectories.
That means although the intermediate evolution is strongly nonadiabatic, our neural network does not overfit 1991 unrelated random curves. Its dependence on system size lies close to a low-dimensional dynamical manifold.

We next test how far this common control law extends beyond the training interval.
Keeping the network parameters fixed, we evaluate every integer $N$ from $2001$ to $8000$ [Fig.~\ref{fig:cross_size_generalization}(c)].
The GHZ fidelity remains above $0.99$ through $N=2655$, whereas the normalized $z$-axis QFI remains above $0.99$ throughout the interval and reaches $F_Q^{(z)}/N^2=0.9961$ at $N=8000$.
The broader extrapolation range of QFI reflects the contribution of near-polar Dicke populations, which retain large spin variance even as population leaks out of the extremal target pair, consistent with Eq.~\eqref{eq:qfi_fidelity_bound}.
Accordingly, the frozen model exhibits substantial zero-shot generalization for metrology, while the high-fidelity GHZ preparation has a more limited extrapolation domain.

\subsection{Sensitivity analyses}
\label{sec:errors}

\begin{figure}[!tp]
\centering
\includegraphics[width=\columnwidth]{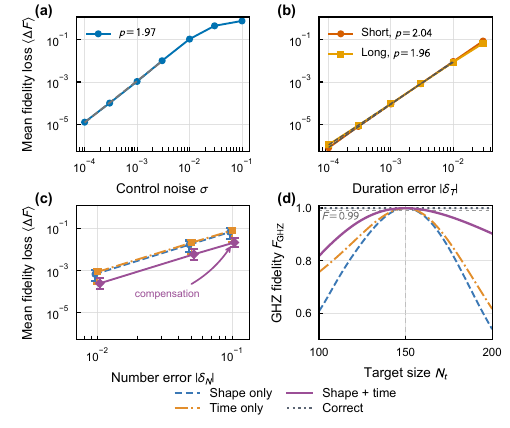}
\caption{(Color online) Robustness to control imperfections and particle-number mismatch.
(a) Fidelity loss under multiplicative waveform noise, averaged over all sizes and ten noise realizations per size.
(b) Fidelity loss under shorter and longer durations, averaged over all sizes. Dashed lines in (a) and (b) are power-law fits in the weak-error regime.
(c) Particle-number mismatch applied to the waveform, duration, or both. Error bars span the range over source sizes.
(d) Terminal fidelity around controller input $N_s=150$ as the true particle number $N_t$ varies, compared against the ideally matched reference ($N_s=N_t$).}
\label{fig:experimental_error_sensitivity_sm}
\end{figure}

Deploying the frozen controller in realistic experiments inevitably exposes the synthesized protocols to hardware imperfections,
including waveform distortion and duration drift, and an uncertain particle number changes both of them.
For the waveform distortion, we model it by injecting multiplicative Gaussian noise of strength $\sigma$.
For timing drift, we rescale the total duration to $T(N)(1+\delta_T)$ at fixed normalized waveform.
As shown in Figs.~\ref{fig:experimental_error_sensitivity_sm}(a) and \ref{fig:experimental_error_sensitivity_sm}(b), the averaged fidelity loss grows quadratically in the weak-error regime for both channels.
The mean fidelity remains $0.9981$ for $\sigma=10^{-3}$ and $0.9984$ under a $\pm0.3\%$ duration drift (see Appendix~\ref{app:errors} for full error models).

Particle-number uncertainty has a different structure.
If the controller receives an estimate $N_s$ while the system contains $N_t$ particles, it supplies the waveform $f_\theta(\xi,N_s)$ and duration $T(N_s)$ to the $N_t$-particle system.
To disentangle their effects, we compare this joint mismatch with errors in the waveform or duration alone, measuring the fidelity loss relative to the ideally matched protocol at $N_t$.
Remarkably, rather than compounding one another, the waveform and timing mismatches partially cancel.
At a $5\%$ number mismatch, isolated waveform and duration mismatches incur mean fidelity losses of $1.63\times10^{-2}$ and $2.04\times10^{-2}$, respectively, whereas applying both together reduces the loss nearly fourfold to $5.72\times10^{-3}$ [Fig.~\ref{fig:experimental_error_sensitivity_sm}(c)].
The waveform and duration changes therefore partially compensate each other.
This compensation also widens the interval of particle numbers over which a fixed protocol remains useful.
For $N_s=150$, waveform-only and duration-only mismatch retain $\mathcal F\geq0.99$ for $144\leq N_t\leq156$.
Applying the estimated waveform and duration together widens this interval to $138\leq N_t\leq162$ [Fig.~\ref{fig:experimental_error_sensitivity_sm}(d)].
Thus, the response to particle-number uncertainty depends on how the waveform and duration vary together along the learned control family.

\begin{figure}[!tp]
\centering
\includegraphics[width=\columnwidth]{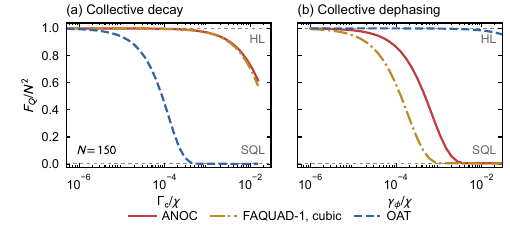}
\caption{(Color online) Metrological sensitivity under decoherence for $N=150$.
Optimal-axis mixed-state QFI after ANOC, FAQUAD-1 with cubic endpoints, and OAT preparation under
(a) collective decay and (b) collective dephasing, scanned separately at fixed noiseless preparation times.
The rates multiply the standard dissipators $\mathcal D[S_-]$ and $\mathcal D[S_z]$, respectively, with $\chi=J/N$.
Dashed horizontal lines mark the Heisenberg limit (HL), $F_Q/N^2=1$, and the standard quantum limit (SQL), $F_Q/N^2=1/N$.
Noise models and protocol definitions are given in Appendix~\ref{app:collective_decoherence}.}
\label{fig:collective_decoherence}
\end{figure}

We further examine two Markovian collective decoherence channels relevant to cavity-QED and atomic platforms: collective decay $\Gamma_{\rm c}\mathcal{D}[S_-]$ induced by cavity photon leakage in cavity-mediated OAT~\cite{norcia2018}, and collective dephasing $\gamma_\phi\mathcal{D}[S_z]$ arising from common fluctuations of the atomic transition frequency.
The master equation and mixed-state QFI are given in Appendix~\ref{app:collective_decoherence}.
For the same collective interaction and $z$-axis GHZ target, ANOC retains substantially more metrological sensitivity than FAQUAD under collective dephasing [Fig.~\ref{fig:collective_decoherence}(b)].
At $\gamma_\phi/\chi=10^{-3}$, it retains $F_Q/N^2=0.230$, about $35$ times the FAQUAD value.
The shorter preparation limits the time spent with macroscopically separated spin components: dephasing damps a Dicke coherence $\rho_{mm'}$ at rate $\gamma_\phi(m-m')^2/2$, reaching $\gamma_\phi N^2/2$ between the two poles.
Under collective decay, both polar-state protocols retain high QFI over a much wider noise range than OAT, with ANOC retaining a modest advantage over FAQUAD as the noise grows [Fig.~\ref{fig:collective_decoherence}(a)].
Their polar branches avoid the $N^2$-enhanced emission of equatorial cats, although the polar coherence still decays at a rate proportional to $N$.
OAT reverses this ordering under dephasing: because $[S_z^2,S_z]=0$, phase diffusion commutes with its preparation and acts as a random azimuthal rotation of the equatorial cat, preserving nearly Heisenberg-limited QFI throughout the plotted range.
Together, Figs.~\ref{fig:collective_decoherence}(a) and \ref{fig:collective_decoherence}(b) highlight a fundamental orientation trade-off: equatorial cats evade $S_z$ dephasing during twisting but succumb rapidly to superradiant decay, whereas polar $\ket{\mathrm{GHZ}_z^+}$ states suppress radiative branch distinguishability at the expense of $\mathcal{O}(N^2)$ dephasing sensitivity, making ANOC's QSL-scaling speedup decisive whenever phase noise is present, and motivating future extensions that incorporate open-system dynamics directly into training to learn noise-resistant control fields.

\section{Conclusions}
\label{sec:discussion}

In summary, we have introduced ANOC, a machine-learning framework for the fast and scalable preparation of GHZ states in the LMG model.
Spectral and phase-space evidence shows that the learned protocols actively exploit nonadiabatic excitation and multilevel interference, evolving through critical stretching, nonadiabatic transport, and terminal capture.
These controls form a smooth, low-dimensional cross-size family and support zero-shot extrapolation.
Under particle-number uncertainty, simultaneous waveform and duration errors partially compensate each other, enhancing experimental robustness.
Moreover, we investigate the behavior of our schemes in the presence of decoherence, finding that the learned protocols further avoid the rapid collapse of OAT under collective decay and retain more robustness than quasiadiabatic schemes under collective dephasing.
Our work paves the way for generating large-scale GHZ states, which have significant applications in quantum metrology and quantum information science.

\begin{acknowledgments}
We acknowledge the use of AI assistants (OpenAI Codex, Claude Code, Gemini, and DeepSeek)
for assistance with literature organization, code debugging, translation, and language editing.
All derivations, numerical results, and manuscript text were reviewed and verified by the authors.
\end{acknowledgments}

\section*{Data Availability}
The data, trained model weights, and simulation scripts that support the findings of this article are openly available on Zenodo~\cite{zenodo_anoc_data}.

\FloatBarrier
\appendix

\section{Symmetry and controllability}
\label{app:model}

\subsection{Even-parity reduction}

We derive the reduced matrices of the collective-spin Hamiltonian in
Eq.~\eqref{eq:lmg_dimensionless}.  Both $S_z^2$ and $S_x$ commute with
$\mathbf S^2$, and the permutation-symmetric initial state has total spin
$j=N/2$.  Its evolution therefore stays in the $(N+1)$-dimensional Dicke
space spanned by $\ket{j,m}_z$, with $m=-j,-j+1,\ldots,j$.  In this basis,
\begin{equation}
\begin{gathered}
S_z\ket{j,m}_z=m\ket{j,m}_z,
\\
{}_z\!\bra{j,m+1}S_x\ket{j,m}_z
=\frac{\sqrt{(j-m)(j+m+1)}}{2}.
\end{gathered}
\label{eq:dicke_matrix_elements_sm}
\end{equation}
Thus the interaction is diagonal, while the transverse field couples
neighboring Dicke states.

The remaining reduction follows from the $x$-parity operator,
\begin{equation}
\Pi_x=e^{i\pi(j-S_x)}
=e^{i\pi N/2}\prod_{i=1}^{N}e^{-i\pi\sigma_x^{(i)}/2}
=\prod_{i=1}^{N}\sigma_x^{(i)}.
\label{eq:parity_operator_sm}
\end{equation}
It exchanges $\ket{j,m}_z$ and $\ket{j,-m}_z$, leaving $S_x$ and $S_z^2$
unchanged.  Since $[\Pi_x,\mathcal H_N]=0$ and the initial state has
$\Pi_x=+1$, opposite Dicke components retain equal complex amplitudes
throughout the evolution:
\begin{equation}
{}_z\!\braket{j,m}{\psi_N(\xi)}
={}_z\!\braket{j,-m}{\psi_N(\xi)}.
\label{eq:parity_action_sm}
\end{equation}
We can therefore combine each pair into a single basis state.  For even
$N$, the orthonormal basis is
\begin{equation}
\begin{gathered}
\ket{0}_{+}=\ket{j,0}_z,
\\
\ket{m}_{+}=\frac{\ket{j,m}_z+\ket{j,-m}_z}{\sqrt2},
\quad m=1,\ldots,j.
\end{gathered}
\label{eq:even_parity_basis_even_N}
\end{equation}
For odd $N$, there is no $m=0$ state, and we use
\begin{equation}
\ket{m}_{+}=\frac{\ket{j,m}_z+\ket{j,-m}_z}{\sqrt2},
\quad m=\frac12,\frac32,\ldots,j.
\label{eq:even_parity_basis_odd_N}
\end{equation}
Counting these states gives $d_N=\lfloor N/2\rfloor+1$ in both cases.

The matrix elements follow by inserting these combinations into
Eq.~\eqref{eq:dicke_matrix_elements_sm}.  For even $N$,
\begin{align}
S_z^2\big|_+
&=\operatorname{diag}(0,1^2,2^2,\ldots,j^2),
\label{eq:sz2_even_N}\\
S_x\big|_+
&=\sqrt{\frac{j(j+1)}{2}}
\left(\ket{1}_{+}\bra{0}_{+}+\ket{0}_{+}\bra{1}_{+}\right)
\nonumber\\
&\quad+\sum_{m=1}^{j-1}\frac{\sqrt{(j-m)(j+m+1)}}{2}
\nonumber\\
&\qquad\qquad\times\left(\ket{m+1}_{+}\bra{m}_{+}+\mathrm{h.c.}\right).
\label{eq:sx_even_N}
\end{align}
Here $\mathrm{h.c.}$ denotes the Hermitian conjugate.  The first coupling
acquires a factor $\sqrt2$ because the two transitions
from $m=0$ to $m=\pm1$ add coherently.  For odd $N$,
\begin{align}
S_z^2\big|_+
&=\operatorname{diag}\!\left[
\left(\frac12\right)^2,\left(\frac32\right)^2,\ldots,j^2\right],
\label{eq:sz2_odd_N}\\
S_x\big|_+
&=\frac{N+1}{4}\ket{\tfrac12}_{+}\bra{\tfrac12}_{+}
\nonumber\\
&\quad+\sum_{m=1/2}^{j-1}\frac{\sqrt{(j-m)(j+m+1)}}{2}
\nonumber\\
&\qquad\qquad\times\left(\ket{m+1}_{+}\bra{m}_{+}+\mathrm{h.c.}\right).
\label{eq:sx_odd_N}
\end{align}
Here the coupling between $m=-1/2$ and $m=1/2$ becomes a diagonal element
of the reduced matrix.  Apart from these boundary terms, both cases have
the same nearest-neighbor structure.  This gives the diagonal interaction
and tridiagonal control operator used in the physics layer.

Parity also fixes the relative phase of the target cat.  The two extremal
Dicke states form the degenerate ground-state space at $f=0$, so an
equal-weight superposition can generally be written as
\begin{equation}
\ket{\mathrm{GHZ}_z(\phi)}
=\frac{\ket{j,+j}_z+e^{i\phi}\ket{j,-j}_z}{\sqrt2}.
\label{eq:ghz_phase_sm}
\end{equation}
Applying $\Pi_x$ exchanges the two branches.  Equal complex amplitudes,
as required by Eq.~\eqref{eq:parity_action_sm}, then give
\begin{equation}
e^{i\phi}=1,
\qquad
\ket{\mathrm{GHZ}_z(\phi)}=\ket{\mathrm{GHZ}_z^+}=\ket{j}_{+}.
\label{eq:ghz_target_sm}
\end{equation}
Thus the symmetry selects the phase used in the main text and makes the
target the unique ground state within the even-parity sector.

The same symmetry determines which excitation gaps enter the dynamics.
Writing the parity of an instantaneous eigenstate explicitly as $+$ or
$-$, we find
\begin{equation}
\begin{aligned}
\bra{E_{k,-}}S_x\ket{E_{\ell,+}}
&=\bra{E_{k,-}}\Pi_x^\dagger S_x\Pi_x\ket{E_{\ell,+}}\\
&=-\bra{E_{k,-}}S_x\ket{E_{\ell,+}}=0.
\end{aligned}
\label{eq:parity_transition_selection_sm}
\end{equation}
Since changing $f$ couples through $\partial_f\mathcal H_N=-S_x$, an
opposite-parity level cannot be populated by the control.  The lowest
even-parity excitation gap is therefore the relevant \emph{dynamical
gap}~\cite{caneva2008dynamical}.  All eigenstates and gaps in
Sec.~\ref{sec:dynamics} refer to this sector.  In the full Dicke spectrum,
the opposite-parity partner of the ground state becomes degenerate with
it at $f=0$, while the even-parity gap remains finite.  More generally, the
reduced spectrum is nondegenerate throughout $0\leq f\leq1$: at $f=0$ its
diagonal energies $-m^2/N$ are distinct, and at $f>0$ its nonzero
nearest-neighbor couplings make it an irreducible real symmetric
tridiagonal matrix, which has simple eigenvalues.

\subsection{Controllability and reachability}

We now show that the transverse control can connect any two pure states
in the even-parity sector.  According to the Lie-algebraic controllability
theorems~\cite{Ramakrishna1995,Schirmer2001,Dalessandro2007}, it is sufficient
to generate all traceless skew-Hermitian matrices on this space.  A similar
construction was used by Zhang, Chi, and Hu~\cite{zhang2024torn} to establish
controllability in the full symmetric Dicke space.  Here we work with the
two generators $iS_z^2/N$ and $iS_x$ restricted to the even-parity sector
and give the matrix construction explicitly.

For two basis states labeled by $m<n$, the elementary rotation generators
are
\begin{equation}
\begin{gathered}
X_{mn}=i\left(\ket{m}_{+}\bra{n}_{+}
+\ket{n}_{+}\bra{m}_{+}\right),
\\
Y_{mn}=\ket{m}_{+}\bra{n}_{+}-\ket{n}_{+}\bra{m}_{+},
\\
X_{mn}\big|_{m,n}=\begin{pmatrix}0&i\\i&0\end{pmatrix},
\qquad
Y_{mn}\big|_{m,n}=\begin{pmatrix}0&1\\-1&0\end{pmatrix}.
\end{gathered}
\label{eq:pair_generators_sm}
\end{equation}
The displayed blocks act on $(\ket{m}_{+},\ket{n}_{+})$, with all other
entries zero.  Together with diagonal phase generators, these matrices
span $\mathfrak{su}(d_N)$.  Our first step is to obtain them separately
for each neighboring pair, even though the single field $f$ drives all
neighboring transitions at once.

The case $N=4$ illustrates how the interaction separates these
transitions.  In the ordered basis
$(\ket{0}_{+},\ket{1}_{+},\ket{2}_{+})$, we have
\begin{equation}
\frac{S_z^2}{4}\bigg|_+
=\begin{pmatrix}0&0&0\\0&1/4&0\\0&0&1\end{pmatrix},
\qquad
S_x\big|_+
=\begin{pmatrix}0&\sqrt3&0\\\sqrt3&0&1\\0&1&0\end{pmatrix}.
\label{eq:n4_control_matrices_sm}
\end{equation}
The two interaction-energy spacings are $1/4$ and $3/4$.  Commuting twice
with the diagonal generator weights each coupling by the square of its
spacing.  To follow this operation, define
\begin{equation}
C_0=iS_x,
\qquad
C_{r+1}=-\left[i\frac{S_z^2}{N},
\left[i\frac{S_z^2}{N},C_r\right]\right].
\label{eq:commutator_sequence_sm}
\end{equation}
For $N=4$, the first such matrix is
\begin{equation}
C_1=\frac{i}{16}
\begin{pmatrix}0&\sqrt3&0\\\sqrt3&0&9\\0&9&0\end{pmatrix}.
\label{eq:n4_double_commutator_sm}
\end{equation}
We can now cancel either coupling by taking a linear combination:
\begin{equation}
\begin{aligned}
\frac{9C_0-16C_1}{8\sqrt3}
&=i\begin{pmatrix}0&1&0\\1&0&0\\0&0&0\end{pmatrix}=X_{01},\\[2pt]
\frac{16C_1-C_0}{8}
&=i\begin{pmatrix}0&0&0\\0&0&1\\0&1&0\end{pmatrix}=X_{12}.
\end{aligned}
\label{eq:n4_isolated_edges_sm}
\end{equation}
Both neighboring rotation generators therefore belong to the dynamical
Lie algebra.

The same argument extends to arbitrary $N\geq2$.  Every neighboring
coupling in Eqs.~\eqref{eq:sx_even_N} and \eqref{eq:sx_odd_N} is nonzero,
and its interaction-energy spacing is
\begin{equation}
\frac{(m+1)^2-m^2}{N}=\frac{2m+1}{N}.
\label{eq:distinct_transition_frequencies_sm}
\end{equation}
These spacings are positive and pairwise distinct.  Repeated application
of Eq.~\eqref{eq:commutator_sequence_sm} gives
\begin{equation}
C_r=\sum_m
\left(\frac{2m+1}{N}\right)^{2r}
{}_{+}\!\bra{m}S_x\ket{m+1}_{+}\,X_{m,m+1},
\label{eq:weighted_edges_sm}
\end{equation}
for $r\geq1$, where the sum runs over all $d_N-1$ neighboring pairs.  For odd $N$, the
extra diagonal element of $S_x$ commutes with $S_z^2$ and drops out at the
first commutator.  The coefficients in
$C_1,\ldots,C_{d_N-1}$ form a Vandermonde system in the distinct nonzero
numbers $[(2m+1)/N]^2$, multiplied by nonzero column factors.
This system is invertible, so its linear combinations isolate every
$X_{m,m+1}$, just as in Eq.~\eqref{eq:n4_isolated_edges_sm}.

Once a neighboring $X_{m,m+1}$ has been obtained, one more commutator gives
the other rotation generator, and their mutual commutator gives a
diagonal phase difference:
\begin{equation}
\begin{aligned}
\left[i\frac{S_z^2}{N},X_{m,m+1}\right]
&=\frac{2m+1}{N}Y_{m,m+1},\\
[X_{m,m+1},Y_{m,m+1}]
&=-2i\bigl(\ket{m}_{+}\bra{m}_{+}\\
&\qquad\quad
-\ket{m+1}_{+}\bra{m+1}_{+}\bigr).
\end{aligned}
\label{eq:edge_and_diagonal_commutators_sm}
\end{equation}
We next connect more distant states.  Two rotations that share one basis
state generate a rotation between their other two states.  For $m<n<p$,
\begin{equation}
[Y_{mn},Y_{np}]=Y_{mp},
\qquad
[Y_{mn},X_{np}]=X_{mp}.
\label{eq:long_range_commutators_sm}
\end{equation}
Applying these relations along the chain produces $X_{mn}$ and $Y_{mn}$
for every pair.  The $d_N-1$ neighboring diagonal differences in
Eq.~\eqref{eq:edge_and_diagonal_commutators_sm} span all traceless diagonal
generators.  We have thus generated all $d_N^2-1$ independent directions of
$\mathfrak{su}(d_N)$.  Finally, subtracting the traceless part of
$iS_z^2/N$ leaves a nonzero multiple of $i\mathbb I$, completing
$\mathfrak u(d_N)$.

We finish by checking the allowed control interval.  The shift
$f=1/2+u$ places the control in $-1/2\leq u\leq1/2$ and preserves the
generated algebra:
\begin{equation}
\begin{gathered}
\operatorname{Lie}\!\left\{
i\left(\frac{S_z^2}{N}+\frac{S_x}{2}\right),iS_x\right\}\\
=\operatorname{Lie}\!\left\{i\frac{S_z^2}{N},iS_x\right\}
=\mathfrak u(d_N).
\end{gathered}
\label{eq:bounded_control_lie_algebra_sm}
\end{equation}
The controllability theorem for compact unitary groups therefore ensures
that piecewise-continuous fields within $0\leq f\leq1$ can realize any
unitary transformation in this sector~\cite{Ramakrishna1995,Dalessandro2007}.
In particular, a field connecting the initial coherent state to
$\ket{\mathrm{GHZ}_z^+}$ exists at a finite duration.  With this reachability
established, ANOC seeks smooth protocols at the prescribed $T(N)$, with
fixed endpoint values and a shared dependence on system size.

\section{GHZ fidelity and QFI}
\label{app:qfi}

For our noiseless even-parity evolution, the population of the target GHZ state contributes
$N^2\mathcal F$ to the $z$-axis quantum Fisher information (QFI).  The remaining
Dicke populations contribute additional nonnegative spin variance.  We use
this observation to derive Eq.~\eqref{eq:qfi_fidelity_bound}, keeping the
fixed $z$-axis sensitivity distinct from the sensitivity optimized over all
collective-spin axes.

Let $\mathbf n=(n_x,n_y,n_z)$ be a unit vector and
$S_{\mathbf n}=n_xS_x+n_yS_y+n_zS_z$.  Encoding a phase $\varphi$ maps the
final state to $e^{-i\varphi S_{\mathbf n}}\ket{\psi_N(1)}$.  For this pure
state family, the QFI is~\cite{pezze2018}
\begin{equation}
F_Q[\ket{\psi_N(1)},S_{\mathbf n}]
=4\left[\langle S_{\mathbf n}^2\rangle-\langle S_{\mathbf n}\rangle^2\right].
\label{eq:pure_state_directional_qfi_sm}
\end{equation}
Here all expectation values are taken in the final state $\ket{\psi_N(1)}$.
The $z$-axis quantity used throughout the article is
$F_Q^{(z)}=F_Q[\ket{\psi_N(1)},S_z]$.  If the collective-spin axis may also be
optimized, we denote the resulting QFI by
\begin{equation}
F_Q
=\max_{|\mathbf n|=1}F_Q[\ket{\psi_N(1)},S_{\mathbf n}]
=4\lambda_{\max}(\Sigma),
\label{eq:optimized_qfi_sm}
\end{equation}
where $\Sigma_{\mu\nu}=\langle S_\mu S_\nu+S_\nu S_\mu\rangle/2
-\langle S_\mu\rangle\langle S_\nu\rangle$ is the collective-spin
covariance matrix, with $\mu,\nu\in\{x,y,z\}$.
The spectrum of every collective component $S_{\mathbf n}$ lies between
$-j$ and $j$.  Its variance is therefore at most $j^2$, giving
$F_Q^{(z)}\le F_Q\le4j^2=N^2$.

For our even-parity evolution, the $z$-axis variance simplifies further.  Since
$\Pi_x^\dagger S_z\Pi_x=-S_z$ and
$\Pi_x\ket{\psi_N(1)}=\ket{\psi_N(1)}$, we have
\begin{equation}
\bra{\psi_N(1)}S_z\ket{\psi_N(1)}
=-\bra{\psi_N(1)}S_z\ket{\psi_N(1)}=0.
\label{eq:zero_sz_expectation_sm}
\end{equation}

We next expand the final state in the parity basis introduced in
Eqs.~\eqref{eq:even_parity_basis_even_N} and
\eqref{eq:even_parity_basis_odd_N}:
\begin{equation}
\ket{\psi_N(1)}
=c_j\ket{j}_{+}+\sum_{m<j}c_m\ket{m}_{+},
\quad
|c_j|^2+\sum_{m<j}|c_m|^2=1.
\label{eq:final_state_parity_expansion_sm}
\end{equation}
The sum runs over the nonnegative $m$ values allowed for the given parity of
$N$.  Equation~\eqref{eq:ghz_target_sm} gives
$\mathcal{F}=|c_j|^2$, while
$S_z^2\ket{m}_{+}=m^2\ket{m}_{+}$.  Substituting these two facts into
Eq.~\eqref{eq:pure_state_directional_qfi_sm} with $\mathbf n=\hat{\mathbf z}$ yields
\begin{align}
\frac{F_Q^{(z)}}{N^2}
&=\frac{1}{j^2}\left(j^2|c_j|^2
  +\sum_{m<j}m^2|c_m|^2\right)\nonumber\\
&=\mathcal{F}
  +\sum_{m<j}\left(\frac{m}{j}\right)^2|c_m|^2
\ge \mathcal{F},
\label{eq:qfi_lower_bound_sm}
\end{align}
where we used $j=N/2$.  The GHZ population alone therefore supplies a lower
bound on the normalized QFI.

The residual population also bounds how far the QFI can exceed this value.
Among the remaining Dicke states, the largest magnetic quantum number is
$j-1$, so
\begin{equation}
\sum_{m<j}m^2|c_m|^2
\le (j-1)^2\sum_{m<j}|c_m|^2
=(j-1)^2(1-\mathcal{F}).
\label{eq:qfi_leakage_bound_sm}
\end{equation}
Combining Eqs.~\eqref{eq:qfi_lower_bound_sm} and
\eqref{eq:qfi_leakage_bound_sm}, we recover the inequality used in the main
text,
\begin{equation}
\mathcal{F}
\le \frac{F_Q^{(z)}}{N^2}
\le \mathcal{F}
 +(1-\mathcal{F})\left(1-\frac{2}{N}\right)^2
\le 1.
\label{eq:qfi_fidelity_bound_sm}
\end{equation}
High GHZ fidelity therefore guarantees near-Heisenberg sensitivity for the
specified $z$-axis encoding as well as for an optimized encoding axis.

The converse statement is much weaker.  For $N>2$, consider the even-parity
cat one Dicke level below the target,
\begin{equation}
\ket{j-1}_{+}
=\frac{\ket{j,j-1}_z+\ket{j,-j+1}_z}{\sqrt2}.
\label{eq:nearby_cat_counterexample_sm}
\end{equation}
It has $\mathcal{F}=0$ but $F_Q^{(z)}/N^2=(1-2/N)^2\to1$ as
$N\to\infty$.  Thus, substantial metrological sensitivity can survive
population leakage into near-polar Dicke states.  At the exact value
$F_Q^{(z)}=N^2$, Eq.~\eqref{eq:qfi_fidelity_bound_sm} instead requires
$\mathcal F=1$.  This distinction explains both our choice of training
objective and the different extrapolation ranges of fidelity and QFI.

Decoherence during preparation generally produces a mixed state.  We write
the final density matrix as $\rho_N=\sum_a p_a\ket{a}\bra{a}$, with
$p_a\geq0$ and $\sum_a p_a=1$.  For the same unitary phase encoding,
$\rho_N(\varphi)=e^{-i\varphi S_{\mathbf n}}\rho_N e^{i\varphi S_{\mathbf n}}$,
the QFI is~\cite{braunstein1994,pezze2018}
\begin{equation}
F_Q[\rho_N,S_{\mathbf n}]
=2\sum_{a,b:p_a+p_b>0}
\frac{(p_a-p_b)^2}{p_a+p_b}
\left|\bra{a}S_{\mathbf n}\ket{b}\right|^2.
\label{eq:mixed_qfi_collective}
\end{equation}
We again use $F_Q^{(z)}=F_Q[\rho_N,S_z]$ for the fixed axis and maximize
over $\mathbf n$ to obtain $F_Q$.
The spin variance now provides an upper bound,
\begin{equation}
0\leq F_Q[\rho_N,S_{\mathbf n}]
\leq4\operatorname{Var}_{\rho_N}(S_{\mathbf n})\leq N^2,
\label{eq:mixed_qfi_variance_bound_sm}
\end{equation}
where $\operatorname{Var}_{\rho_N}(S_{\mathbf n})
=\operatorname{Tr}(\rho_NS_{\mathbf n}^2)
-[\operatorname{Tr}(\rho_NS_{\mathbf n})]^2$.
Thus, the covariance-matrix expression in
Eq.~\eqref{eq:optimized_qfi_sm} applies to pure states, whereas we use
Eq.~\eqref{eq:mixed_qfi_collective} for the dissipative calculations.

There is a useful exception for the $z$ axis.  If $\rho_N$ is supported
entirely in the even-parity sector, $S_z$ maps each occupied eigenvector
into the empty odd-parity sector.  Equation~\eqref{eq:mixed_qfi_collective}
then gives $F_Q^{(z)}=4\operatorname{Tr}(\rho_NS_z^2)$, and the two-sided
bound in Eq.~\eqref{eq:qfi_fidelity_bound_sm} survives even for a mixed
state.  Collective jumps can populate both parity sectors, so the
decoherence calculations require a more general bound.

For an arbitrary density matrix, the GHZ fidelity is
$\mathcal F=\bra{\mathrm{GHZ}_z^+}\rho_N\ket{\mathrm{GHZ}_z^+}$.
It gives the tight lower bound~\cite{apellaniz2017}
\begin{equation}
\frac{F_Q^{(z)}}{N^2}\geq
\begin{cases}
(2\mathcal F-1)^2,&\mathcal F>1/2,\\
0,&\mathcal F\leq1/2.
\end{cases}
\label{eq:mixed_qfi_fidelity_bound_sm}
\end{equation}
We can understand this bound directly from the coherence between the two
poles.  Write $\rho_{mm'}={}_z\!\bra{j,m}\rho_N\ket{j,m'}_z$ and let
$P_{\rm pole}=\rho_{j,j}+\rho_{-j,-j}$ be their total population.  Then
$\mathcal F=P_{\rm pole}/2+\operatorname{Re}\rho_{j,-j}$.
Removing coherences between the polar subspace and its complement
commutes with the phase encoding and cannot increase the QFI.
The polar block alone therefore gives, for $P_{\rm pole}>0$,
\begin{equation}
\frac{F_Q^{(z)}}{N^2}
\geq\frac{4|\rho_{j,-j}|^2}{P_{\rm pole}}.
\label{eq:polar_coherence_qfi_bound_sm}
\end{equation}
For $\mathcal F>1/2$, we have
$2|\rho_{j,-j}|\geq2\mathcal F-P_{\rm pole}\geq2\mathcal F-1>0$.
Together with $P_{\rm pole}\leq1$, this proves the first branch of
Eq.~\eqref{eq:mixed_qfi_fidelity_bound_sm}.  The second follows from
nonnegativity of the QFI.

The loss of coherence is particularly clear in a mixture of the two cat
phases,
\begin{equation}
\begin{aligned}
\rho_N={}&\mathcal F\ket{\mathrm{GHZ}_z^+}\bra{\mathrm{GHZ}_z^+}\\
&+(1-\mathcal F)\ket{\mathrm{GHZ}_z^-}\bra{\mathrm{GHZ}_z^-},
\end{aligned}
\label{eq:dephased_ghz_example_sm}
\end{equation}
where $\ket{\mathrm{GHZ}_z^-}
=(\ket{j,j}_z-\ket{j,-j}_z)/\sqrt2$.
For this state, $4\operatorname{Var}(S_z)/N^2=1$ at every mixing ratio,
while $F_Q^{(z)}/N^2=(2\mathcal F-1)^2$.
At $\mathcal F=1/2$, the mixture has equal polar populations and no
coherence between them, giving zero $z$-axis QFI despite maximal spin
variance.  For $\mathcal F\geq1/2$, it saturates
Eq.~\eqref{eq:mixed_qfi_fidelity_bound_sm}.
Near-unit GHZ fidelity still guarantees near-Heisenberg QFI for a mixed
state, although the general lower bound is weaker than the linear
even-parity bound.

Finally, the quantum Cram\'er--Rao bound uses the QFI of the actual phase
encoding for either pure or mixed probes~\cite{braunstein1994,pezze2018}.
When the collective-spin encoding
axis is chosen optimally, it reads
\begin{equation}
\Delta\varphi_{\mathrm{QCRB}}
=\frac{1}{\sqrt{\nu F_Q}},
\label{eq:qcrb_sm}
\end{equation}
where $\nu$ is the number of independent repetitions.  For a fixed $z$-axis
encoding, the same expression holds with $F_Q$ replaced by $F_Q^{(z)}$.
Attaining this sensitivity requires a compatible readout.  For an ideal GHZ
probe, the QFI can be saturated by parity readout at an appropriate working
point, by time reversal followed by projection onto the initial state, or by
more general interaction-based readouts
\cite{bollinger1996,monz2011,macri2016,nolan2017}.

\section{Adiabatic references}
\label{app:time}
The time comparison in Fig.~\ref{fig:preparation_time_landscape_sm} measures all durations in the extensive energy units of Eq.~\eqref{eq:lmg_dimensionless}.
For pure one-axis twisting (OAT), $|\chi|=J/N$ gives $T=\pi N/2$~\cite{kitagawa1993}.
The Caneva reference curve is $T_{\mathrm{QSL}}(N)=\pi/\Delta_c(N)$, evaluated from the exact finite-size gap $\Delta_c$ between the two lowest full-spectrum levels at $f=1$ after conversion to the same units~\cite{caneva2011speed}.
Below we construct the adiabatic reference protocols shown alongside these curves and analyze their size scaling.

We construct the adiabatic references using the dynamically accessible
even-parity spectrum discussed in Appendix~\ref{app:model}.
For the gaps $\Delta_k(f)=E_{k,+}(f)-E_{0,+}(f)$, the corresponding
transition matrix elements are
\begin{equation}
M_k(f)=\left|\bra{E_{k,+}(f)}S_x\ket{E_{0,+}(f)}\right|.
\label{eq:adiabatic_matrix_element}
\end{equation}
Since $\partial_f\mathcal H_N=-S_x$, differentiating the instantaneous
eigenvalue equation gives
$|\langle E_{k,+}|\partial_f E_{0,+}\rangle|=M_k/\Delta_k$.
Comparing this change of the eigenstate with the excitation frequency
leads to the local adiabatic condition
\begin{equation}
\frac{1}{T}\left|\frac{df}{d\xi}\right|
\frac{M_k(f)}{\Delta_k(f)^2}\ll1.
\label{eq:local_adiabatic_condition}
\end{equation}
A faster sweep, a stronger transition coupling, or a smaller gap makes
excitation more likely.  A constant sweep rate spends time in the
large-gap, high-field region while crossing the narrow-gap region too
quickly.  To assess the capability of adiabatic passage, we therefore
redistribute the sweep rate using the local spectral information.
We construct the adiabatic references under conditions deliberately
favorable to adiabatic passage.

The linear reference is $f(\xi)=f_i(1-\xi)$.
For the spectrum-adapted protocols, we assign a local weight $R(f)$ and
define the cumulative adiabatic coordinate
\begin{equation}
q(f)=\int_f^{f_i}R(u)\,du,
\qquad q[f(\xi)]=q(0)S_p(\xi).
\label{eq:adiabatic_coordinate}
\end{equation}
We integrate $R$ and invert this relation to obtain the waveform.
Equivalently, $df/d\xi=-q(0)S_p'(\xi)/R[f(\xi)]$, so a large weight
slows the sweep.  Gap-LA uses only the lowest excitation gap.
FAQUAD-1 also includes its transition matrix element, while RMS-8
combines up to eight excitation channels
[Table~\ref{tab:adiabatic_schedules}]~\cite{roland2002,martinez2015faquad}.
With $S_p(\xi)=\xi$, FAQUAD-1 keeps the first-channel adiabaticity
parameter constant.  We smooth the endpoints by choosing
\begin{equation}
\begin{aligned}
S_2(\xi)&=3\xi^2-2\xi^3,\\
S_3(\xi)&=10\xi^3-15\xi^4+6\xi^5.
\end{aligned}
\label{eq:adiabatic_endpoint_maps}
\end{equation}
Both maps have zero first derivatives at the endpoints, and $S_3$ also
has zero second derivatives.  Cubic and quintic thus describe the
endpoint maps applied to the cumulative coordinate.

\begin{table}[!htbp]
\centering
\caption{Spectrum-adapted reference schedules. All use $f_i=10$ and $f_f=0$.}
\label{tab:adiabatic_schedules}
\begin{tabular}{lll}
\toprule
Schedule & Weight $R(f)$ & Endpoint map\\
\midrule
Gap-LA & $1/\Delta_1^2$ & Cubic, $S_2$\\
FAQUAD-1 & $M_1/\Delta_1^2$ & Cubic, $S_2$\\
RMS-8 & $\bigl[\sum_{k=1}^{\min(8,d_N-1)}M_k^2/\Delta_k^4\bigr]^{1/2}$ & Cubic, $S_2$\\
FAQUAD-1 & $M_1/\Delta_1^2$ & Quintic, $S_3$\\
\bottomrule
\end{tabular}
\end{table}

Each reference starts from the exact ground state at $f_i=10$ and ends
at $f=0$.  We count the duration after this initial state has been
prepared.  The high-field tail of $q(0)$ explains why $f_i=10$ is already
sufficiently large.  For $f\gg1$, perturbation around the $+x$ coherent
state gives
\begin{equation}
\Delta_1(f)\simeq2f,\qquad
M_1(f)\simeq\frac{1}{4f}\sqrt{\frac{2(N-1)}{N}}.
\label{eq:adiabatic_high_field}
\end{equation}
Thus $R(f)\propto f^{-2}$ for Gap-LA and $R(f)\propto f^{-3}$ for
FAQUAD-1.  Both integrals converge as $f_i\to\infty$.
At $N=100$, extending the upper limit from $10$ to infinity adds only
$0.78\%$ to the Gap-LA weight and $0.0050\%$ to the FAQUAD-1 weight,
with essentially the same latter fraction for RMS-8.
The omitted high-field interval therefore carries very little of the
local adiabatic time budget.

\begin{figure*}[!t]
\centering
\includegraphics[width=\textwidth]{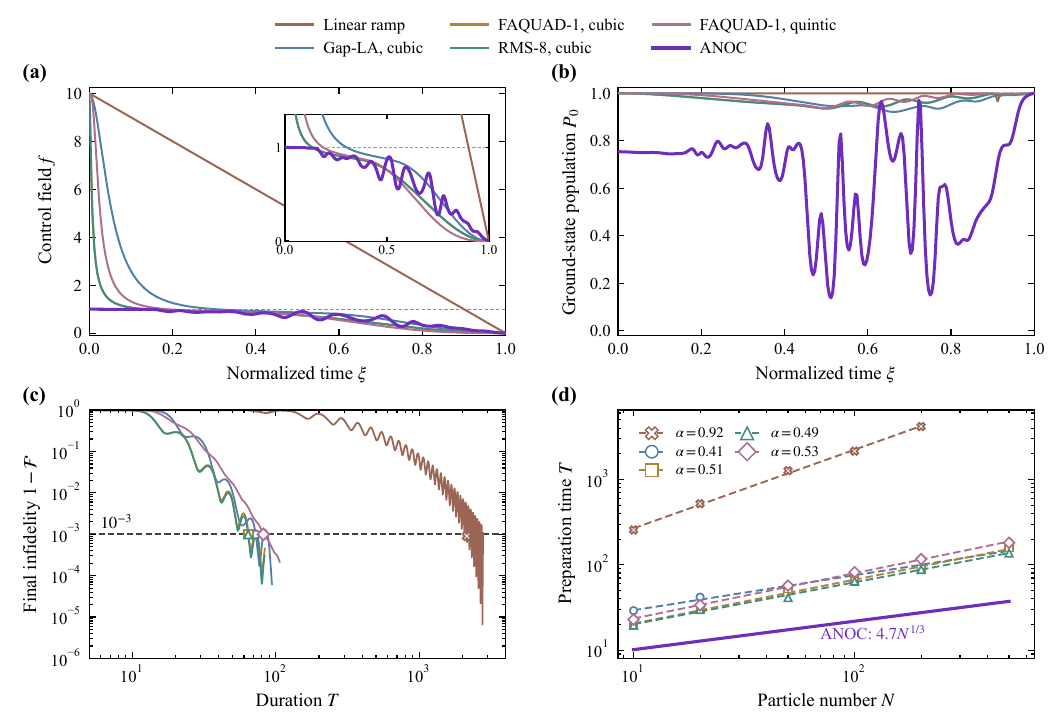}
\caption{(Color online) Adiabatic reference protocols and their time scales.
(a) Control waveforms and (b) instantaneous ground-state populations for
$N=100$, including ANOC for comparison.
Each reference uses its selected duration satisfying $\mathcal F\geq0.999$;
ANOC uses $T=4.7N^{1/3}$ and starts from the $+x$ coherent state.
(c) Final infidelity as a function of duration for the five reference
waveforms.  The horizontal line marks $1-\mathcal F=10^{-3}$ and symbols
mark the selected durations.
(d) Size dependence of the reference times.  Symbols are numerical
results and dashed lines are fits to $T=A N^\alpha$ over the displayed
sizes; the ANOC duration is shown for comparison.}
\label{fig:adiabatic_diagnostics}
\end{figure*}

For each fixed waveform, we vary $T$ and record the earliest crossing of
$\mathcal F=0.999$.  We first bracket this crossing on a logarithmic time
grid, refine the interval by bisection to a relative width below $10^{-3}$,
and verify the result with twice as many CF4 steps.
Because residual excitations accumulate different dynamical phases, the
terminal fidelity can oscillate with $T$ before settling above the
threshold~\cite{martinez2015faquad}, as shown by the duration scans in
Fig.~\ref{fig:adiabatic_diagnostics}(c).

The spectrum-adapted waveforms pass rapidly through the high-field
region and slow down near the critical point
[Fig.~\ref{fig:adiabatic_diagnostics}(a)], concentrating time where
critical slowing down makes ground-state following difficult.
The reference protocols retain most of their population in the
instantaneous ground state: their minimum populations lie between
$0.92$ and $0.97$ [Fig.~\ref{fig:adiabatic_diagnostics}(b)].
ANOC instead drives the ground-state population down to $0.14$ before
returning to the target, revealing a markedly different preparation path.

Caneva et al.~\cite{caneva2011speed} found
$T_{\mathrm{linear}}\propto\Delta_c^{-3}\propto N$ for linear annealing
in the LMG model.  Equation~\eqref{eq:local_adiabatic_condition} gives a
direct interpretation: in the finite-size critical region,
$\Delta_1\sim N^{-1/3}$ and $M_1\sim N^{1/3}$, so
$M_1/\Delta_1^2\sim N$.  A linear sweep through a fixed field interval
therefore requires a duration proportional to $N$ at fixed local
adiabaticity.  The fitted exponent is $0.92$ over our five sizes
$N=10$--$200$ [Fig.~\ref{fig:adiabatic_diagnostics}(d)].

FAQUAD redistributes this time, but the critical region accounts for
only part of its cost.  That region has width $N^{-2/3}$ in $f$, so its
contribution to $\int R(f)\,df$ scales as $N^{1/3}$.
After crossing it, the two ground-state wave packets still have to
travel to the poles through the ordered phase $0<f<1$.
As $N$ increases, each packet becomes narrower in angle, requiring
slower transport to maintain the same degree of ground-state following.
In the ordered phase, taking the even-parity combination of the
large-$N$ harmonic expansions around the two classical minima
$(f,0,\pm\sqrt{1-f^2})$ gives
\begin{equation}
\Delta_1(f)\simeq\sqrt{1-f^2},\qquad
M_1(f)\simeq\frac{\sqrt N}{2}(1-f^2)^{1/4},
\label{eq:adiabatic_ordered_phase}
\end{equation}
so that the ordered-phase contribution to the FAQUAD weight is
\begin{equation}
\int_0^1\frac{M_1(f)}{\Delta_1(f)^2}\,df
\simeq\frac{\sqrt N}{2}\int_0^1\frac{df}{(1-f^2)^{3/4}}
\propto N^{1/2}.
\label{eq:adiabatic_transport_scaling}
\end{equation}
The integral is finite, so this ordered-phase contribution eventually
outgrows the $N^{1/3}$ critical contribution.
More generally, requiring the local parameter in
Eq.~\eqref{eq:local_adiabatic_condition} to stay below a fixed
$\epsilon$ gives, for a monotone passage,
\begin{equation}
T\geq\frac{1}{\epsilon}
\int_0^{f_i}\frac{M_1(f)}{\Delta_1(f)^2}\,df
\propto N^{1/2}.
\label{eq:adiabatic_transport_time}
\end{equation}
This transport cost is consistent with the fitted exponents $0.51$,
$0.49$, and $0.53$ for cubic FAQUAD-1, RMS-8, and quintic FAQUAD-1,
respectively, over $N=10$--$500$.
To achieve $T\propto N^{1/3}$, the ANOC protocols therefore have to
depart from this locally adiabatic ground-state-following route,
as seen directly in Fig.~\ref{fig:adiabatic_diagnostics}(b).

\section{CF4--Chebyshev forward propagation}
\label{app:forward}

Training requires repeated propagation of quantum states across a broad
range of system sizes.  We therefore seek both a low cost per time step
and a small number of steps at the required accuracy.  The tridiagonal
Hamiltonian in the parity basis provides the first opportunity because each
matrix--vector product costs only $\mathcal O(N)$.
We preserve this structure by combining CF4 time ordering with Chebyshev
exponential actions.  CF4 accounts for the changing control field through
two exponentials per step, and the Chebyshev recurrence applies each
exponential directly to the state.

These two parts introduce different numerical errors.  The first
replaces the time-ordered evolution of a varying Hamiltonian by a finite
product of exponentials. We call this the \emph{time-ordering error}.  The
second approximates the action of each exponential on a state. We call this
the \emph{exponential-action error}.  Schematically, for a $p$th-order
time discretization with $K$ steps and two exponentials per step,
\begin{equation}
e_\psi
\lesssim C_{\mathrm{ord}}K^{-p}
+\mathcal O(2K\epsilon_{\exp})+e_{\mathrm{round}},
\label{eq:propagator_error_budget_sm}
\end{equation}
where $\epsilon_{\exp}$ is the tolerance of each exponential.  Evaluating a
midpoint exponential to machine precision still leaves a second-order
time-ordering error.  To realize fourth-order convergence, we therefore need
both a fourth-order time formula and sufficiently accurate exponential actions.

\subsection{Fourth-order time ordering}

We divide the normalized time interval of
Eq.~\eqref{eq:normalized_schrodinger} into $K$ equal steps, with boundaries
$\xi_n=n/K$ and time increment $\delta\tau=T(N)/K$.
On the $n$th interval the exact propagator is
\begin{equation}
\begin{aligned}
U_n&=\mathcal T\exp\!\left[
-i\delta\tau\int_0^1
\mathcal H_N\!\left(\xi_n+\frac{s}{K}\right)ds
\right]
\\
&=\exp(\Omega_n).
\end{aligned}
\label{eq:exact_step_magnus_sm}
\end{equation}
The first two terms of the Magnus exponent are
\begin{align}
\Omega_n={}&-i\delta\tau\int_0^1
\mathcal H_N\!\left(\xi_n+\frac{s}{K}\right)ds
\nonumber\\
&-\frac{\delta\tau^2}{2}
\int_0^1ds_1\int_0^{s_1}ds_2\,
\Biggl[
\mathcal H_N\!\left(\xi_n+\frac{s_1}{K}\right),
\nonumber\\
&\hspace{20mm}
\mathcal H_N\!\left(\xi_n+\frac{s_2}{K}\right)
\Biggr]+\cdots .
\label{eq:magnus_first_terms_sm}
\end{align}
A direct fourth-order Magnus implementation would evaluate these commutators.
Instead, we sample the Hamiltonian at the two Gauss--Legendre nodes
\begin{equation}
\xi_{n,1}=\frac{n+\frac12-\frac{\sqrt3}{6}}{K},
\qquad
\xi_{n,2}=\frac{n+\frac12+\frac{\sqrt3}{6}}{K}.
\label{eq:cf4_gauss_nodes_sm}
\end{equation}
Their special role follows from two-point Gauss quadrature:
\begin{equation}
\int_0^1q(s)\,ds
=\frac12q\!\left(\frac12-\frac{\sqrt3}{6}\right)
+\frac12q\!\left(\frac12+\frac{\sqrt3}{6}\right)
.
\label{eq:gauss_exactness_sm}
\end{equation}
This identity holds for every polynomial of degree at most three.
The nodes therefore reproduce all moments needed at fourth order.  We then
seek a symmetric product of two exponentials whose Baker--Campbell--Hausdorff
expansion matches Eq.~\eqref{eq:magnus_first_terms_sm} through
$\delta\tau^4$.  Matching the ordinary and commutator terms gives
\begin{equation}
\begin{gathered}
a_1=\frac{3-2\sqrt3}{12},
\qquad
a_2=\frac{3+2\sqrt3}{12},
\\ a_1+a_2=\frac12.
\end{gathered}
\label{eq:cf4_coefficients_sm}
\end{equation}
The two exponent matrices are
\begin{equation}
\begin{aligned}
\mathcal G_{n,R}&=
a_2\mathcal H_N(\xi_{n,1})+a_1\mathcal H_N(\xi_{n,2}),\\
\mathcal G_{n,L}&=
a_1\mathcal H_N(\xi_{n,1})+a_2\mathcal H_N(\xi_{n,2}).
\end{aligned}
\label{eq:cf4_generators_sm}
\end{equation}
The CF4:2 step then reads~\cite{alvermann2011}
\begin{equation}
\begin{aligned}
\ket{\psi_N(\xi_{n+1})}
={}&e^{-i\delta\tau\mathcal G_{n,L}}
e^{-i\delta\tau\mathcal G_{n,R}}\ket{\psi_N(\xi_n)}
\\
&+\mathcal O(\delta\tau^5).
\end{aligned}
\label{eq:cf4_step_sm}
\end{equation}
The right exponential acts first.  The method is called
commutator-free because neither exponent contains an explicit commutator.
The ordered product reproduces the required commutator contributions through
its Baker--Campbell--Hausdorff expansion.
Both generators are linear combinations of the original Hamiltonian and
remain tridiagonal.  Fourth-order time ordering thus requires just two
exponential actions with the same sparse structure.
The local error is
$\mathcal O(\delta\tau^5)$, giving a global
$\mathcal O(K^{-4})$ time-ordering error for a smooth control field.
A detailed coefficient derivation is given in Ref.~\cite{alvermann2011}.

\begin{figure*}[!t]
\begin{center}
\begin{minipage}{0.96\textwidth}
\refstepcounter{smalgorithm}\label{alg:cf4_cheb_sm}
\textbf{Algorithm~\thesmalgorithm. CF4--Chebyshev forward propagation for one
system size.}
\vspace{1mm}
\hrule
\vspace{1mm}
\begin{algorithmic}[1]
\Require $N$, $T(N)$, $K$, $f_\theta(\xi,N)$, and
$\epsilon_{\mathrm{Ch}}$
\Ensure Boundary states $\{\ket{\psi_N(\xi_n)}\}_{n=0}^{K}$ and cached Gauss-node controls
\State Construct or reuse the parity-basis arrays for $S_z^2/N$, $S_x$, and
$\ket{\psi_N(0)}$.
\State Set $\delta\tau\gets T(N)/K$ and
$\ket{\psi_N(\xi_0)}\gets\ket{\psi_N(0)}$.
\State Construct or retrieve the common spectral bounds and the Chebyshev order $M$ and coefficients for $(N,K)$.
\For{$n=0,1,\ldots,K-1$}
  \State Evaluate and cache $f_{n,1}\gets f_\theta(\xi_{n,1},N)$ and
  $f_{n,2}\gets f_\theta(\xi_{n,2},N)$.
  \State Form $\mathcal G_{n,R}$ and $\mathcal G_{n,L}$ from these controls using Eq.~\eqref{eq:cf4_generators_sm}.
  \State $\displaystyle \ket v\gets
  \operatorname{ChebyshevAction}\!\left(
  \mathcal G_{n,R},
  \delta\tau,\ket{\psi_N(\xi_n)},M\right)$.
  \State $\displaystyle \ket{\psi_N(\xi_{n+1})}\gets
  \operatorname{ChebyshevAction}\!\left(
  \mathcal G_{n,L},
  \delta\tau,\ket v,M\right)$.
\EndFor
\State \Return all boundary states and cached Gauss-node controls.
\end{algorithmic}
\vspace{1mm}
\hrule
\end{minipage}
\end{center}
\end{figure*}

\begin{table*}[!t]
\caption{Leading cost for one forward trajectory. Working memory excludes
stored trajectories and time-node caches.}
\label{tab:propagator_complexity_sm}
\begin{ruledtabular}
\begin{tabular}{lccc}
Method & Global order & Total work & Working memory \\
\hline
CF4--Chebyshev & 4 & $\mathcal O(KMN)$ & $\mathcal O(N)$ \\
CF4--Lanczos & 4 & $\mathcal O[K(m_{\mathrm L}^2N+m_{\mathrm L}^3)]$
& $\mathcal O(m_{\mathrm L}N)$ \\
Dense CF4 & 4 & $\mathcal O(KN^3)$ & $\mathcal O(N^2)$ \\
EM2--Chebyshev & 2 & $\mathcal O(KMN)$ & $\mathcal O(N)$ \\
\end{tabular}
\end{ruledtabular}
\end{table*}

\subsection{Chebyshev exponential action}

To evaluate either exponential, we use the Chebyshev polynomials, which
are bounded on $[-1,1]$.  Denoting either Hermitian generator by
$\mathcal G$ and an enclosing spectral interval by
$[E_{\min},E_{\max}]$, we first rescale the matrix:
\begin{equation}
\begin{aligned}
\overline E=\frac{E_{\max}+E_{\min}}2,\qquad
\Delta E=\frac{E_{\max}-E_{\min}}2,\\
\widetilde{\mathcal G}
=\frac{\mathcal G-\overline E}{\Delta E},
\end{aligned}
\label{eq:chebyshev_scaling_sm}
\end{equation}
so that the spectrum of $\widetilde{\mathcal G}$ lies in $[-1,1]$.
The Jacobi--Anger expansion of $e^{-izx}$ in Chebyshev polynomials then
applies to every eigenvalue of $\widetilde{\mathcal G}$.
For an arbitrary vector $\ket v$, this gives~\cite{talezer1984}
\begin{equation}
\begin{aligned}
e^{-i\delta\tau\mathcal G}\ket v
&=e^{-i\delta\tau\overline E}
\Biggl[
J_0(\Delta E\,\delta\tau)\ket v
\\
&\quad+2\sum_{m=1}^{M}(-i)^mJ_m(\Delta E\,\delta\tau)
\\
&\qquad\times
T_m^{\mathrm{Ch}}(\widetilde{\mathcal G})\ket v
\Biggr]+\ket{R_M}.
\end{aligned}
\label{eq:chebyshev_expansion_sm}
\end{equation}
Because $\lvert T_m^{\mathrm{Ch}}(x)\rvert\leq1$ on this interval,
\begin{equation}
\|R_M\|_2
\leq2\sum_{m=M+1}^{\infty}
\left|J_m(\Delta E\,\delta\tau)\right|\,\|v\|_2.
\label{eq:chebyshev_tail_bound_sm}
\end{equation}
Here $J_m$ is the Bessel function of the first kind and
$T_m^{\mathrm{Ch}}$ is the Chebyshev polynomial of the first kind.
The required vectors follow from the three-term recurrence
\begin{equation}
\begin{aligned}
\ket{\phi_0}=\ket v,\qquad
\ket{\phi_1}=\widetilde{\mathcal G}\ket v,\\
\ket{\phi_{m+1}}
=2\widetilde{\mathcal G}\ket{\phi_m}-\ket{\phi_{m-1}}.
\end{aligned}
\label{eq:chebyshev_recurrence_sm}
\end{equation}
Thus only the two latest recurrence vectors and the accumulated result need
to be stored.  Applying $\widetilde{\mathcal G}$ uses the diagonal of
$S_z^2$ and the diagonal and off-diagonal arrays of $S_x$ from
Eqs.~\eqref{eq:sz2_even_N}--\eqref{eq:sx_odd_N}; one application costs
$\mathcal O(N)$.

We choose the smallest $M$ for which the next 16 weighted Bessel coefficients
$2|J_m(\Delta E\delta\tau)|$ are below $\epsilon_{\mathrm{Ch}}$.
The training configuration uses $\epsilon_{\mathrm{Ch}}=10^{-11}$ and a
maximum order of 512.  This practical stopping rule samples the decaying Bessel tail;
Eq.~\eqref{eq:chebyshev_tail_bound_sm} gives the error bound in terms of the
complete tail.  If the maximum order is insufficient, we refine $K$.
We monitor norm drift from polynomial truncation and independently compare
the exponential action with dense exponentials.

For training, we precompute a common spectral interval for each $N$.
Since $0\leq f\leq1$, the coefficient of $-S_x$ in either CF4 generator
lies between $a_1$ and $a_2$.  The smallest eigenvalue is concave in this
coefficient and the largest is convex.  The minimum of the former and
maximum of the latter are therefore attained at the interval endpoints.
We obtain the enclosing bounds from extremal tridiagonal eigensolves of
$-S_z^2/(2N)-a_1S_x$ and $-S_z^2/(2N)-a_2S_x$, add a roundoff margin,
and reuse them throughout training.  For each $(N,K)$, the polynomial
order and Bessel coefficients can also be cached.

\begin{figure*}[!tp]
\includegraphics[width=\textwidth]{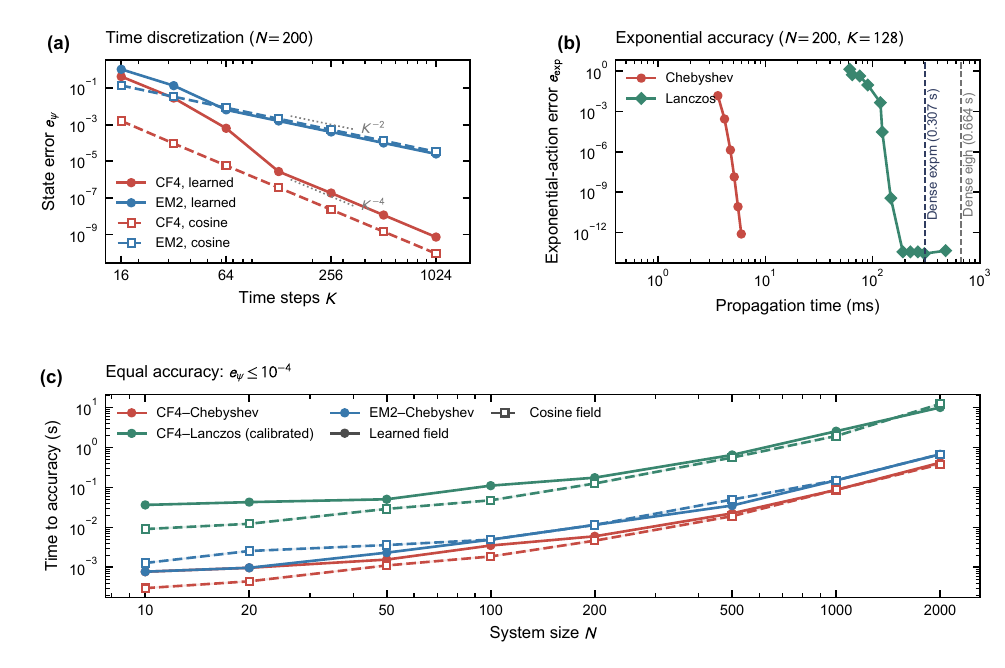}
\caption{Accuracy and GPU cost of forward propagation.
(a) Time-discretization error at $N=200$ for the learned and cosine fields,
using CF4 or the exponential midpoint method (EM2) with converged Chebyshev
actions. Gray dotted lines indicate second- and fourth-order convergence.
(b) Exponential-action error for the learned field at $N=200$, $K=128$,
relative to a converged evaluation of the same CF4 map. Points vary the
Chebyshev tolerance or Lanczos dimension. Vertical dashed lines give the
full-trajectory runtimes of dense diagonalization and matrix exponentiation.
(c) Time to reach $e_\psi\leq10^{-4}$ across system sizes. Both CF4
implementations use the same time grid, with the Lanczos dimension chosen
to make its exponential-action error negligible. Filled circles and solid
lines denote the learned field; open squares and dashed lines denote the
cosine field. Timings are medians of five runs on an NVIDIA RTX 5090.
Error bars in (b) and shaded bands in (c) span the interquartile range.}
\label{fig:cf4_chebyshev_benchmark_sm}
\end{figure*}

\subsection{Pseudocode and complexity}

Algorithm~\ref{alg:cf4_cheb_sm} assembles the forward calculation, with
$\operatorname{ChebyshevAction}$ evaluated by
Eqs.~\eqref{eq:chebyshev_expansion_sm} and \eqref{eq:chebyshev_recurrence_sm}.
The parity-basis arrays and spectral bounds are constructed once for each
$N$.  At each training update, the forward sweep retains the boundary
states and the two Gauss-node control values per interval for the reverse
sweep in Appendix~\ref{app:adjoint}.  A forward-only evaluation can
discard each boundary state after forming the next one.

The reduced dimension is $d_N=\lfloor N/2\rfloor+1=\mathcal O(N)$.
A Chebyshev exponential therefore costs $\mathcal O(MN)$, and a forward
trajectory costs
\begin{equation}
\mathcal C_{\mathrm{CF4-Ch}}=\mathcal O(KMN).
\label{eq:cf4_cheb_complexity_sm}
\end{equation}
The forward-only recurrence workspace is $\mathcal O(N)$.  Retaining the $K+1$
boundary states for the reverse sweep changes trajectory storage to
$\mathcal O(KN)$.  The polynomial order is controlled mainly by
$\Delta E\,T(N)/K$, so $K$ and $M$ cannot be varied independently when
estimating runtime.

Table~\ref{tab:propagator_complexity_sm} compares the leading costs of the
tested implementations.  The Lanczos count assumes full reorthogonalization;
$m_{\mathrm L}$ is the Krylov dimension~\cite{saad1992}.  Dense
diagonalization and scaling-and-squaring discard the tridiagonal
structure~\cite{almohy2009}.  The second-order exponential midpoint method
(EM2) uses a single action of
$\exp[-i\delta\tau\mathcal H_N(\xi_n+1/(2K))]$ per step.
Its smaller cost per step must be weighed against the finer grid needed
at a given state accuracy.

\subsection{Accuracy and runtime}

We first separate the two error sources, then compare complete propagators
at a common state accuracy.  We test both the cosine field
$f(\xi)=\cos(\pi\xi/2)$ and the learned control field, with
$T(N)=4.7N^{1/3}$.  All methods solve
Eq.~\eqref{eq:normalized_schrodinger} in the same even-parity basis,
starting from the same spin-coherent state.  We use double precision on an
NVIDIA RTX 5090 GPU, with the Chebyshev recurrence fused in CUDA.
Control samples, tridiagonal arrays, spectral bounds,
and Chebyshev coefficients are prepared before timing.  Each timed run
propagates the complete trajectory, including Lanczos reorthogonalization
and projected-matrix exponentiation where applicable.  After two warm-up
runs, we report the median and interquartile range of five synchronized
wall-time measurements.

We measure the phase-insensitive state error
\begin{equation}
e_\psi=\min_{\varphi}\left\|
\ket{\psi_{\mathrm{num}}}-e^{i\varphi}\ket{\psi_{\mathrm{ref}}}
\right\|_2.
\label{eq:phase_insensitive_state_error_sm}
\end{equation}
For these accuracy tests, we choose the Chebyshev order from the summed
tail in Eq.~\eqref{eq:chebyshev_tail_bound_sm}, using common Gershgorin
spectral bounds.  The reference uses an exponential-action tolerance of
$2\times10^{-15}$ and successive grid doubling until the change is below
$2\times10^{-10}$.  The resulting reference grids have $K=4096$ or $8192$.
We also check the $N=200$ trajectories against an independent adaptive
DOP853 integration~\cite{hairer1993}.

Figure~\ref{fig:cf4_chebyshev_benchmark_sm}(a) isolates time ordering by
giving EM2 and CF4 the same tightly converged Chebyshev backend.
The learned field has more temporal structure than the cosine baseline,
and its CF4 error is larger on coarse grids.  Once this structure is
resolved, fourth-order convergence emerges for both fields.  Fits over
$128\leq K\leq1024$ give orders $3.98$ and $4.00$ for the learned and
cosine fields, respectively, while EM2 gives $2.00$ in both cases.

Panel (b) fixes the CF4 time grid and varies only the exponential action.
Here $e_{\mathrm{exp}}$ is the state distance from a converged evaluation of
that same finite-grid map, so it isolates the accumulated exponential-action
error.  The reference agrees with both dense implementations to within
$6\times10^{-14}$.  Chebyshev reaches $e_{\mathrm{exp}}=7.7\times10^{-13}$
in $5.95$ ms.  Its short recurrence is particularly well suited to the
tridiagonal Hamiltonian.  Lanczos additionally stores an orthogonal basis
and exponentiates a projected matrix.  We use two-pass full
reorthogonalization, with the basis-vector projections evaluated in
parallel on the GPU.

Panel (c) compares complete propagators at $e_\psi\leq10^{-4}$.
For CF4 and EM2 we use Chebyshev tolerance $10^{-13}$ and select the
smallest tested dyadic grid satisfying $e_\psi\leq8\times10^{-5}$,
leaving a margin below the target error.  CF4--Lanczos uses the same
grid as CF4--Chebyshev, with its Krylov dimension increased until the
same-map state error is below $5\times10^{-11}$.
At $N=2000$, propagation of the learned field takes $0.417$ s with
CF4--Chebyshev and $10.1$ s with CF4--Lanczos.

The comparison with EM2 shows how time accuracy translates into runtime.
For the learned field at $N=1000$ and $2000$, CF4 needs $K=128$ and $256$,
respectively, whereas EM2 needs $2048$ and $4096$ steps.  This sixteenfold
reduction in step count gives speedups of $1.73$ and $1.63$.
CF4 uses two exponential actions per step, and its longer steps require
higher Chebyshev orders.  These costs explain the difference between the
step-count reduction and the measured speedup.  Together, the tests show
why both time ordering and exponential implementation matter for efficient
high-accuracy propagation.

\section{Order-matched continuous adjoint}
\label{app:adjoint}

A fourth-order state at the final time does not by itself give a fourth-order
optimization gradient.  In early tests, combining a high-order forward
trajectory with a lower-order costate or gradient quadrature made the complete
gradient converge only at second order.  The resulting fine grid erased much
of the speed gained by CF4.  This observation led to a stricter rule: the
state propagation, costate propagation, and integral that joins the physics
layer to the network must all be fourth order. We therefore derive the continuous
gradient first, then match its backward propagation and quadrature to the
fourth-order forward scheme.  The adjoint supplies the derivative through
the physical evolution, while automatic differentiation evaluates the
network response $\nabla_\theta f_\theta$.

\subsection{Continuous adjoint}

For one system size, the loss is
$\ell_N=-\ln \mathcal{F}_{N}$, with
$ \mathcal{F}_{N}
=\lvert\langle\mathrm{GHZ}_z^+|\psi_N(1)\rangle\rvert^2$.
To derive its variation, we enforce the Schr\"odinger equation through
\begin{equation}
\begin{aligned}
\widetilde\ell_N=\ell_N-2\operatorname{Re}\int_0^1d\xi\,
\bra{\lambda_N(\xi)}
\\
{}\times\left[\frac{d}{d\xi}+iT(N)\mathcal H_N(\xi)\right]
\ket{\psi_N(\xi)}.
\end{aligned}
\label{eq:augmented_loss_sm}
\end{equation}
Integrating the variation of $d\ket{\psi_N}/d\xi$ by parts leaves an
interior term proportional to
$\ket{\dot\lambda_N}+iT(N)\mathcal H_N\ket{\lambda_N}$.
It vanishes when
\begin{equation}
\frac{d}{d\xi}\ket{\lambda_N(\xi)}
=-iT(N)\mathcal H_N(\xi)\ket{\lambda_N(\xi)}.
\label{eq:continuous_adjoint_sm}
\end{equation}
Thus the costate obeys the same Schr\"odinger equation as the state, but is
integrated from $\xi=1$ to $0$.  To determine its terminal condition, we
write the loss variation explicitly:
\begin{equation}
\begin{aligned}
\delta\ell_N={}&-\frac{2}{\mathcal F_N}\operatorname{Re}\Bigl[
\langle\mathrm{GHZ}_z^+|\psi_N(1)\rangle^*
\\
&\qquad\times
\langle\mathrm{GHZ}_z^+|\delta\psi_N(1)\rangle\Bigr].
\end{aligned}
\label{eq:terminal_loss_variation_sm}
\end{equation}
The boundary term from integration by parts is
$-2\operatorname{Re}\langle\lambda_N(1)|\delta\psi_N(1)\rangle$.
Cancelling it against Eq.~\eqref{eq:terminal_loss_variation_sm} gives
\begin{equation}
\ket{\lambda_N(1)}
=-\frac{
\langle\mathrm{GHZ}_z^+|\psi_N(1)\rangle
}{\mathcal{F}_{N}}
\ket{\mathrm{GHZ}_z^+}.
\label{eq:terminal_costate_sm}
\end{equation}
Finally, because
$\partial\mathcal H_N/\partial f=-S_x$, the field derivative is
\begin{equation}
\frac{\delta\ell_N}{\delta f_\theta(\xi,N)}
=-2T(N)\operatorname{Im}
\langle\lambda_N(\xi)|S_x|\psi_N(\xi)\rangle.
\label{eq:continuous_field_gradient_sm}
\end{equation}
Equations~\eqref{eq:continuous_adjoint_sm}--\eqref{eq:continuous_field_gradient_sm}
are the standard state--costate construction for closed quantum
control~\cite{Dalessandro2007,petersson2020}.

In training, we normalize the computed fidelity by the propagated norm.  Differentiating
this normalization adds a terminal component parallel to
$\ket{\psi_N(1)}$.  Under unitary evolution, it remains parallel to
$\ket{\psi_N(\xi)}$ throughout the reverse sweep.  Its contribution to
the field gradient is proportional to
$\operatorname{Im}\langle\psi_N|S_x|\psi_N\rangle=0$, so it leaves
the continuous control gradient unchanged.

\begin{figure*}[!t]
\begin{center}
\begin{minipage}{0.96\textwidth}
\refstepcounter{smalgorithm}\label{alg:continuous_adjoint_sm}
\textbf{Algorithm~\thesmalgorithm. Order-matched continuous-adjoint gradient
for one system size.}
\vspace{1mm}
\hrule
\vspace{1mm}
\begin{algorithmic}[1]
\Require Stored boundary states $\{\ket{\psi_N(\xi_n)}\}$, the two Gauss
controls in every interval, boundary controls $f_\theta(\xi_n,N)$,
$T(N)$, even $K$, and cached Chebyshev coefficients and order $M$
\Ensure Weighted control derivatives and $\nabla_\theta\ell_N$
\State Set $\delta\tau\gets T(N)/K$.
\State Set $\ket\lambda\gets
-\langle\mathrm{GHZ}_z^+|\psi_N(1)\rangle
\ket{\mathrm{GHZ}_z^+}/\mathcal{F}_{N}$.
\State Evaluate and store the terminal field derivative
$-2T(N)\operatorname{Im}\langle\lambda|S_x|\psi_N(1)\rangle$.
\For{$n=K-1,K-2,\ldots,0$}
  \State Form $\mathcal G_{n,L}$ and $\mathcal G_{n,R}$ from the cached Gauss-node controls.
  \State $\displaystyle \ket\lambda\gets
  \operatorname{ChebyshevAction}\!\left(
  \mathcal G_{n,L},-\delta\tau,\ket\lambda,M\right)$.
  \State $\displaystyle \ket\lambda\gets
  \operatorname{ChebyshevAction}\!\left(
  \mathcal G_{n,R},-\delta\tau,\ket\lambda,M\right)$.
  \State Evaluate and store the field derivative
  $-2T(N)\operatorname{Im}
  \langle\lambda|S_x|\psi_N(\xi_n)\rangle$.
\EndFor
\State Multiply the $K+1$ field derivatives by the Simpson weights in
Eq.~\eqref{eq:simpson_weights_sm}.
\State Pass these weighted field derivatives through
$f_\theta(\xi_n,N)$ by automatic differentiation.
\State \Return the weighted control derivatives and $\nabla_\theta\ell_N$.
\end{algorithmic}
\vspace{1mm}
\hrule
\end{minipage}
\end{center}
\end{figure*}

\subsection{Backward propagation and integration}

Using the generators defined in Eq.~\eqref{eq:cf4_generators_sm},
the forward map is
$U_n=e^{-i\delta\tau\mathcal G_{n,L}}
e^{-i\delta\tau\mathcal G_{n,R}}$.  Hermiticity gives
\begin{equation}
\begin{aligned}
\ket{\lambda_N(\xi_n)}
&=U_n^\dagger\ket{\lambda_N(\xi_{n+1})}
\\
&=e^{+i\delta\tau\mathcal G_{n,R}}
e^{+i\delta\tau\mathcal G_{n,L}}
\ket{\lambda_N(\xi_{n+1})}.
\label{eq:backward_cf4_sm}
\end{aligned}
\end{equation}
The original left exponential is undone first.  Numerically, each positive
exponential is obtained by conjugating the Chebyshev coefficients, or
equivalently by calling the same action with $-\delta\tau$.  The state and
costate are therefore available on the same $K+1$ boundary nodes with the
same fourth-order time error.  The spectral bounds and polynomial
coefficients from the forward sweep are reused.

These shared boundary nodes also provide a natural quadrature grid.
Each backward step brings the costate to a stored forward state, so the
gradient density can be evaluated directly, without interpolating either
trajectory.  For even $K$, composite Simpson quadrature assigns
\begin{equation}
(w_0,w_1,\ldots,w_K)
=\frac{1}{3K}(1,4,2,4,\ldots,2,4,1).
\label{eq:simpson_weights_sm}
\end{equation}
The chain rule then gives the mean-loss gradient as
\begin{equation}
\begin{aligned}
\nabla_\theta\mathcal L
\simeq{}&\frac{1}{|\mathcal N_{\mathrm{train}}|}
\sum_{N\in\mathcal N_{\mathrm{train}}}\sum_{n=0}^{K}w_n
\\
&\quad\times\left.
\frac{\delta\ell_N}{\delta f_\theta(\xi,N)}\right|_{\xi=\xi_n}
\nabla_\theta f_\theta(\xi_n,N),
\end{aligned}
\label{eq:simpson_network_gradient_sm}
\end{equation}
with the field derivative supplied by
Eq.~\eqref{eq:continuous_field_gradient_sm}.
The weighted field derivatives are passed to the network as one
vector--Jacobian product.  CF4 propagation of both trajectories and Simpson
quadrature have global error $\mathcal O(K^{-4})$, so the complete
gradient retains fourth-order convergence for a sufficiently smooth field.
Matching these orders makes the forward accuracy useful for optimization:
at a given gradient error, fewer time steps reduce both propagation work
and the number of stored boundary states.

\begin{figure*}[!tp]
\includegraphics[width=\textwidth]{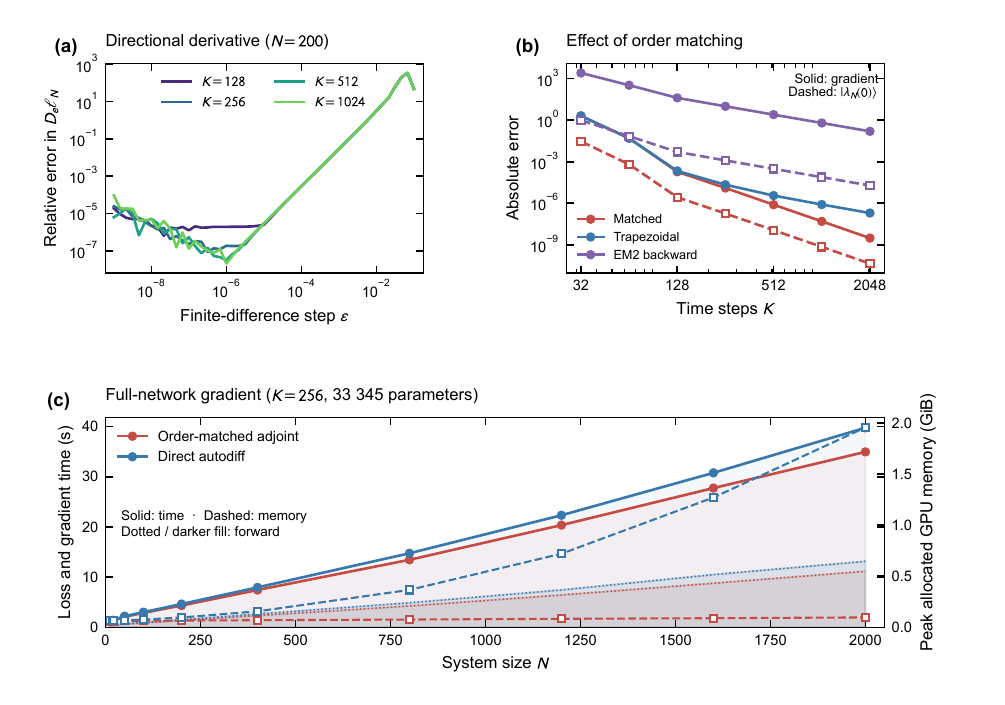}
\caption{Gradient accuracy and GPU cost of the continuous adjoint.
(a) Maximum relative disagreement with centered finite differences over
two smooth field perturbations, using the learned field at $N=200$ and
the loss $\ell_N=-\ln\mathcal F_N$.
(b) Convergence at $N=200$ with CF4 forward propagation in all cases.
The matched scheme uses CF4 backward propagation and Simpson quadrature.
The two comparisons replace only the quadrature by the trapezoidal rule
or only the backward propagation by EM2.  Solid curves show the Euclidean
error of four directional derivatives; dashed curves show the raw complex
state-vector error in $\ket{\lambda_N(0)}$.  The matched and trapezoidal
schemes share the same costate, whose error is plotted once.
(c) Complete loss-and-gradient evaluation for the 33\,345-parameter
controller at $K=256$, using a common unfused PyTorch forward implementation.
The memory-saving adjoint variant reconstructs $\ket{\psi_N}$ while
propagating $\ket{\lambda_N}$ backward; its runtime includes both operations.
Solid curves and filled circles give median runtimes over three runs
(left axis), and dashed curves and open squares give peak allocated GPU
memory (right axis).  Dotted boundaries separate the darker forward-time
fill from the lighter backward-time fill.  All timings use an NVIDIA
RTX 5090.}
\label{fig:continuous_adjoint_benchmark_sm}
\end{figure*}

\subsection{Pseudocode and complexity}

In training, Algorithm~\ref{alg:continuous_adjoint_sm} takes the states and Gauss-node
controls saved by Algorithm~\ref{alg:cf4_cheb_sm}.
We use the costate immediately at each boundary to form a scalar field
derivative, then proceed to the preceding interval.  Only the current
costate and the accumulated field derivatives are needed during this sweep.

The reverse propagation costs another $\mathcal O(KMN)$, while forming the
$K+1$ inner products costs $\mathcal O(KN)$.  Hence one physical
loss-and-gradient evaluation remains $\mathcal O(KMN)$, with one forward
and one reverse propagation sweep.  The stored boundary trajectory is
$\mathcal O(KN)$ for one $N$.  The reverse quantum-state working set is
$\mathcal O(N)$, with another $\mathcal O(K)$ scalar field derivatives.
By contrast, direct automatic differentiation through
the Chebyshev solver without checkpointing retains intermediate recurrence data scaling as
$\mathcal O(KMN)$.  For the complete all-$N$ batch the corresponding sums
over system sizes give the total work and trajectory storage.

\subsection{Gradient validation}

We test the continuous gradient on the learned control field at $N=200$,
using the loss $\ell_N=-\ln\mathcal F_N$ and the dynamics of
Eq.~\eqref{eq:normalized_schrodinger}.  The forward and backward trajectories
use the double-precision Chebyshev implementation of
Appendix~\ref{app:forward}.  We first compare the adjoint prediction with
the change in loss under a small field perturbation, then examine how
the gradient converges when the grid is refined.

For a smooth field perturbation $e(\xi)$, the adjoint predicts the
directional derivative
\begin{equation}
D_e\ell_N
=\int_0^1\frac{\delta\ell_N}{\delta f(\xi)}
e(\xi)\,d\xi.
\label{eq:adjoint_directional_derivative_sm}
\end{equation}
We independently propagate the two perturbed fields $f\pm\varepsilon e$
and compare this prediction with the centered difference
\begin{equation}
\frac{\ell_N[f+\varepsilon e]
-\ell_N[f-\varepsilon e]}{2\varepsilon}.
\label{eq:adjoint_directional_difference_sm}
\end{equation}

Figure~\ref{fig:continuous_adjoint_benchmark_sm}(a) uses the perturbations
$e_j(\xi)=\sqrt{2}\sin(j\pi\xi)$, $j=1,2$, and 49 logarithmically spaced
values of $\varepsilon$ from $10^{-9}$ to $10^{-1}$.  At each step size,
we plot the larger of the two relative discrepancies, each normalized by
its own adjoint derivative.  Large perturbations give finite-difference
truncation error, while very small perturbations amplify floating-point
cancellation.  Between these limits, grid refinement lowers the discrepancy
between the continuous adjoint and the derivative of the discretized
evolution.  At $K=1024$, the minimum discrepancy is $2.0\times10^{-8}$.

To isolate the role of order matching, panel (b) keeps the CF4 forward
trajectory fixed and changes one part of the reverse calculation at a
time.  We compare CF4 with Simpson quadrature, CF4 with trapezoidal
quadrature, and EM2 with Simpson quadrature.  The gradient error is the
Euclidean norm of the errors in $D_{e_j}\ell_N$ for $j=1,\ldots,4$.
The costate error is
$\|\ket{\lambda_N(0)}-\ket{\lambda_{N,\mathrm{ref}}(0)}\|_2$,
with its phase and norm retained.  The reference uses the matched scheme
at $K=8192$.  Independent DOP853 integrations of the state, its field
variations, and the backward costate agree with this reference to
$1.5\times10^{-10}$ in the four-component derivative vector and
$1.2\times10^{-11}$ in the costate.

The matched scheme retains fourth-order convergence in both quantities.
Replacing Simpson quadrature by the trapezoidal rule leaves the costate
unchanged but reduces the gradient to second order.  Replacing backward
CF4 by EM2 makes both quantities second order and produces a much larger
gradient error at the same $K$.  Fits over $512\leq K\leq2048$ give
gradient orders of $4.01$, $2.09$, and $2.00$, respectively.
Thus a lower-order reverse step or quadrature can determine the accuracy
of the entire gradient calculation.  Matching all three operations
allows the training to benefit from the coarse grids made possible by CF4.

\subsection{Computational cost}

We next include the neural network and evaluate gradients with respect to
all 33\,345 parameters.  Figure~\ref{fig:continuous_adjoint_benchmark_sm}(c)
compares the continuous adjoint with direct PyTorch automatic
differentiation through the solver at $K=256$, for ten system sizes from
$N=10$ to $2000$.  Both use the same unfused forward implementation and
cached Chebyshev coefficients.  To reduce trajectory storage in this
single-size benchmark, we use a memory-saving variant of the adjoint:
the forward sweep retains only $\ket{\psi_N(1)}$, and the reverse sweep
reconstructs $\ket{\psi_N(\xi)}$ with the reverse CF4 map while propagating
$\ket{\lambda_N(\xi)}$ backward.  This removes the stored boundary
trajectory at the cost of an additional state propagation, included in
the reported runtime.
The weighted field derivatives are then passed through the network at the
boundary nodes.  Direct differentiation retains the propagation graph
without checkpointing.
After two warm-up runs, we measure three complete loss-and-gradient
evaluations, including network evaluation and backpropagation.
Peak memory is the maximum allocated GPU memory, including live cached
tensors.  Across the tested sizes, the relative difference between the
full parameter gradients is below $3.3\times10^{-5}$.

The largest benefit of this adjoint variant is the reduced storage of
intermediate states.  At $N=2000$, peak memory falls from $2.10$ GB to $0.105$ GB,
approximately a twentyfold reduction, while runtime falls from $39.7$ s
to $34.9$ s.  This comparison isolates the differentiation method on a
common forward implementation.
For full-batch training, we retain the $K+1$ forward boundary states as in
Algorithms~\ref{alg:cf4_cheb_sm} and~\ref{alg:continuous_adjoint_sm}.
At $K=256$, these trajectories occupy only $4.45$ GB for all 1991 sizes,
including padding within batches.  Caching them saves the extra state
propagation, so the reverse sweep evolves only the costate.
We also group nearby system sizes into batches and fuse
the Chebyshev recurrence in CUDA, reducing repeated kernel launches and
global-memory transfers.  With this implementation at $K=256$, one
loss-and-gradient evaluation over all 1991 sizes from $N=10$ to $2000$
takes $2.24$ s and uses $8.58$ GB of peak GPU memory on the same device.
The separately timed physical forward and backward sweeps take about
$1.05$ s and $1.06$ s, respectively.  The combination of fourth-order
matching, compact adjoint storage, and cross-size parallel propagation
makes repeated full-batch training practical.

\section{Training and control landscape}
\label{app:training}
\label{sec:control_landscape_sm}

\begin{table*}[!tp]
\centering
\caption{Network and training settings. Layer widths include the input and output dimensions. SiLU activations follow every hidden linear layer.}
\label{tab:training_configuration}
\begin{tabular}{lp{0.67\textwidth}}
\toprule
Component & Setting\\
\midrule
Size encoder & $1\to64\to64$\\
Time encoding & 16 Fourier frequencies, giving 32 features\\
Control head & $96\to128\to128\to1$\\
Initialization & Xavier-uniform weights and zero biases; the final linear layer is set to zero; random seed 47\\
Arithmetic & Double precision\\
Adam & 1000 updates; learning rate $2\times10^{-4}$; $(\beta_1,\beta_2)=(0.9,0.999)$; $\epsilon=10^{-8}$\\
L-BFGS & Budget of 2000 loss-and-gradient evaluations; history size 100; initial step size 1; strong-Wolfe line search\\
Stopping tolerances & L-BFGS gradient tolerance $10^{-12}$ and change tolerance $10^{-15}$\\
Propagation & $K=128,256$ in alternation for Adam; $K=256$ for L-BFGS; Chebyshev tolerance $10^{-11}$ and maximum order 512\\
\bottomrule
\end{tabular}
\end{table*}

\subsection{Training configuration}

Every training update uses all integer sizes $N=10,\ldots,2000$ with equal weight in the negative-log-fidelity loss.
Table~\ref{tab:training_configuration} collects the network and optimizer settings.
During the Adam stage, we alternate between $K=128$ and $K=256$ so that the network does not overfit a single time grid while keeping early updates fast.
We then fix $K=256$ during L-BFGS because its line search and curvature estimates require successive evaluations of the same discretized objective.
We count each full-batch loss-and-gradient evaluation as one unit of training work.
For Adam this is one epoch, whereas an L-BFGS update may require several evaluations during its line search.

The training budget consists of 1000 Adam epochs followed by up to 2000 L-BFGS evaluations.
The resulting controller is used throughout the preparation, mechanism, generalization, and error-sensitivity analyses.
After training, we evaluate all final fidelities at $K=1024$ to ensure that time discretization errors are negligible.

\subsection{Optimizer ablation}

\begin{figure*}[!tp]
\centering
\includegraphics[width=0.94\textwidth]{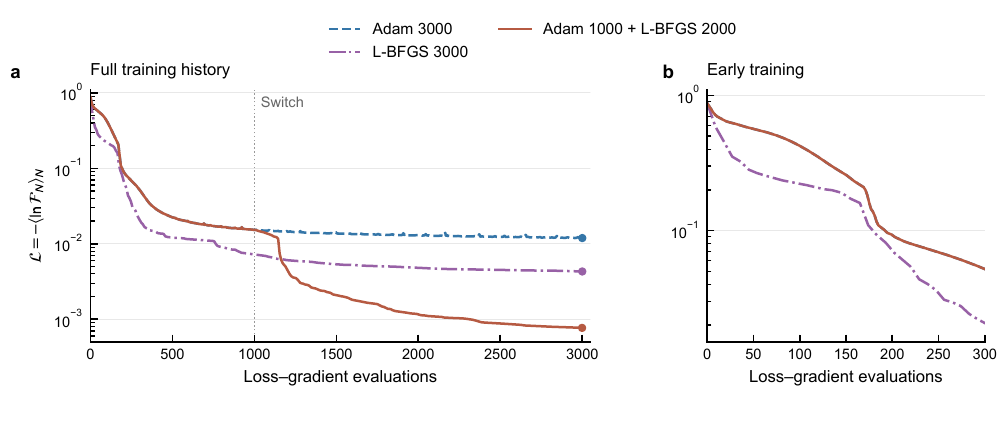}
\caption{(Color online) Training from the same initialization with Adam, L-BFGS, and the two-stage protocol.
(a) Loss over the full training budget. The vertical dashed line marks the optimizer switch.
(b) The first 300 evaluations. The Adam and mixed curves coincide before the switch.
The horizontal axis counts full-batch loss-and-gradient evaluations, including line-search evaluations.
Curves connect sampled losses evaluated on a common time grid.}
\label{fig:optimizer_comparison}
\end{figure*}

Why do we switch optimizers after the initial Adam stage?
Here we compare three protocols with the same initialization and a budget of 3000 loss-and-gradient evaluations: Adam alone, L-BFGS alone, and Adam followed by L-BFGS [Fig.~\ref{fig:optimizer_comparison}].
L-BFGS alone initially reduces the loss faster than Adam.
Yet the most rapid initial descent does not lead to the best final controller.
After the Adam curve levels off near 1000 epochs, switching to L-BFGS triggers a sharp renewed drop, driving the loss to about one twentieth of its value at the switch.
We call this phenomenon \emph{secondary convergence}.
Continuing Adam instead gives little further improvement.

These trajectories suggest complementary roles for the two optimizers: exploration of the nonconvex landscape and refinement within a high-fidelity valley.
Started directly from the cosine guess, L-BFGS follows local curvature into the nearest basin and gets trapped at a suboptimal plateau.
Adam instead uses momentum and per-parameter step sizes to cross the nonconvex landscape and enter a better basin.
Once inside this narrow valley, however, the curvature varies by many orders of magnitude across directions, and the valley floor is tilted relative to the parameter axes.
Because Adam scales each parameter independently, its updates bounce between the steep walls rather than moving along the floor.
L-BFGS overcomes this bottleneck by using recent gradient changes to estimate the inverse Hessian and couple different parameters~\cite{liu1989limited}, allowing it to descend smoothly along the valley.

Table~\ref{tab:optimizer_endpoints} compares the three endpoints and the common Adam-1000 checkpoint.
The mixed endpoint has a loss about 15.5 times smaller than Adam alone and 5.6 times smaller than L-BFGS alone.
Repeating this branching test from three independent random initializations gives final Adam-only losses 3.6 to 15.5 times larger than the mixed loss, confirming that the advantage does not depend on the initial seed.

\begin{table*}[!tp]
\centering
\caption{Preparation performance and extreme Hessian eigenvalues at four checkpoints from the same initialization.
All entries use the uniform loss over $N=10,\ldots,2000$.
The stored mixed endpoint contains 2999 evaluations within the 3000-evaluation budget.}
\label{tab:optimizer_endpoints}
\begin{tabular}{lcccrr}
\toprule
Checkpoint & $\mathcal L$ & $\overline{\mathcal F}$ & $\min_N\mathcal F_N$
& $\lambda_{\min}$ & $\lambda_{\max}$\\
\midrule
Adam, 1000 & $1.53\times10^{-2}$ & 0.98488 & 0.93088 & $-0.362$ & $2.32\times10^3$\\
Adam, 3000 & $1.19\times10^{-2}$ & 0.98818 & 0.96356 & $-0.866$ & $2.58\times10^3$\\
L-BFGS, 3000 & $4.30\times10^{-3}$ & 0.99571 & 0.99155 & $-0.0178$ & $2.95\times10^4$\\
Mixed & $7.69\times10^{-4}$ & 0.99923 & 0.99478 & $-0.00491$ & $9.54\times10^3$\\
\bottomrule
\end{tabular}
\end{table*}

\clearpage
\subsection{Full Hessian calculation}

To resolve this geometry, we construct the full $33\,345\times33\,345$ Hessian $\nabla_\theta^2\mathcal L$ and compute all its eigenvalues.
Directly carrying every parameter variation through the quantum evolution would make the number of propagated tangent directions scale with the network size.
The control field provides a much smaller interface: at each $N$, the propagator depends on the network only through its values at the two Gauss nodes of every CF4 step.
We collect these $2K$ values into $\boldsymbol f_N=(f_{N,1},\ldots,f_{N,2K})^{\mathsf T}$.
The expensive quantum response can therefore be calculated in control space and reused when assembling the parameter Hessian.
This extends the separation between the physics and network layers used for the first-order gradient.

Let $J_N=\partial\boldsymbol f_N/\partial\theta$ be the network Jacobian.
The first-order chain rule is $\nabla_\theta\ell_N=J_N^{\mathsf T}\nabla_{\boldsymbol f_N}\ell_N$.
A second derivative acts on both the control-space gradient and the Jacobian, giving
\begin{equation}
\begin{aligned}
\nabla_\theta^2\ell_N={}
J_N^{\mathsf T}\bigl(\nabla_{\boldsymbol f_N}^2\ell_N\bigr)J_N
+\sum_{j=1}^{2K}
\frac{\partial\ell_N}{\partial f_{N,j}}\nabla_\theta^2 f_{N,j}.
\end{aligned}
\label{eq:full_hessian_matrix_sm}
\end{equation}
In components, the same relation reads
\begin{equation}
\begin{aligned}
\frac{\partial^2\ell_N}{\partial\theta_a\partial\theta_b}
={}&
\sum_{j,k}
\frac{\partial^2\ell_N}{\partial f_{N,j}\partial f_{N,k}}
\frac{\partial f_{N,j}}{\partial\theta_a}
\frac{\partial f_{N,k}}{\partial\theta_b}
\\
&+
\sum_j
\frac{\partial\ell_N}{\partial f_{N,j}}
\frac{\partial^2 f_{N,j}}{\partial\theta_a\partial\theta_b}.
\end{aligned}
\label{eq:full_hessian_chain_sm}
\end{equation}
The first term pulls the quantum-control curvature back into parameter space through the Jacobian.
It is the curvature obtained by locally linearizing the network, as in a Gauss--Newton construction, while retaining the full control-space Hessian.
The second term measures the bending of the neural control map, weighted by the remaining control-space gradient.
It follows directly from the second-order change in the field under a parameter displacement and vanishes at a stationary point of the control-space objective.

In practice, we obtain $\nabla_{\boldsymbol f_N}\ell_N$ and $\nabla_{\boldsymbol f_N}^2\ell_N$ by analytically differentiating the discrete CF4--Chebyshev propagation.
Forward tangent states and discrete adjoints assemble the second derivatives while preserving the tridiagonal matrix-vector structure.
The loss includes the propagated-state normalization described in Appendix~\ref{app:adjoint}.
At the common resolution $K=512$, the quantum calculation therefore involves 1024 control directions instead of 33\,345 parameter directions.
The remaining operations are network derivatives and matrix products, evaluated analytically through the layers and accumulated over all training sizes.
Their average gives $\nabla_\theta^2\mathcal L$.
This factorization confines the costly quantum propagation to the small control interface while retaining the full curvature of the original network.

\begin{figure*}[!tp]
\centering
\includegraphics[width=0.88\textwidth]{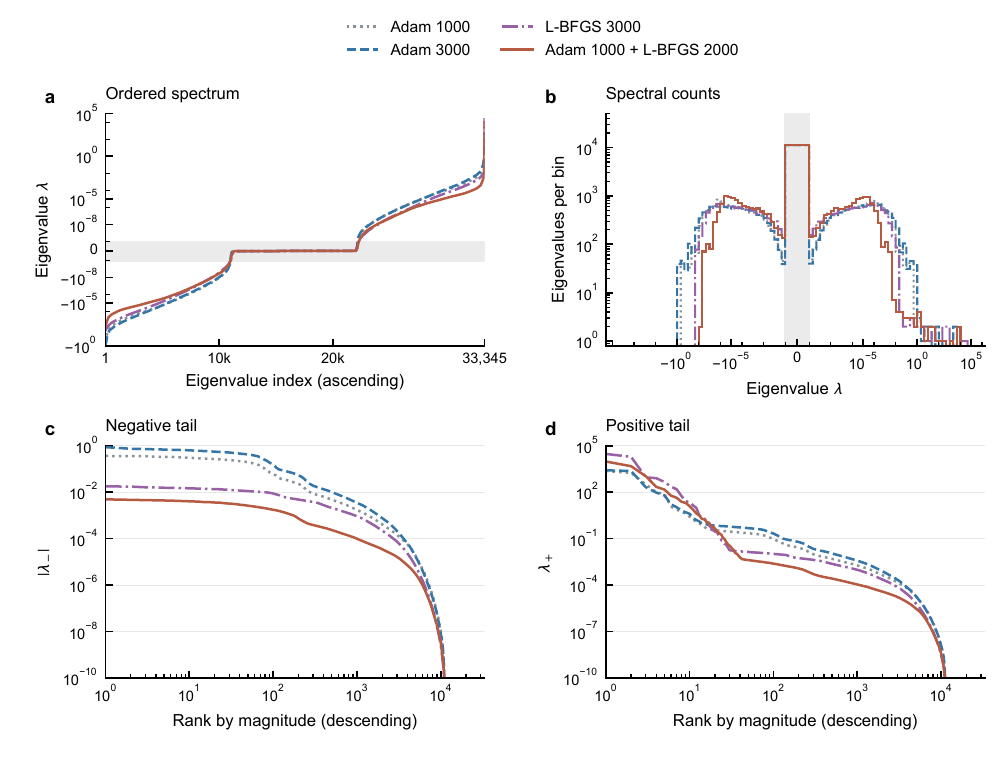}
\caption{(Color online) Complete parameter-Hessian spectra at the four checkpoints in Table~\ref{tab:optimizer_endpoints}.
(a) All $33\,345$ eigenvalues in ascending order.
(b) Eigenvalue counts in common logarithmic bins, with three bins per decade on each side of zero and one central bin spanning $[-10^{-10},10^{-10}]$.
(c) Negative and (d) positive eigenvalues ranked separately by decreasing magnitude.
The eigenvalue axes in (a) and (b) are linear within the shaded central interval and logarithmic outside it. Panels (c) and (d) display magnitudes above $10^{-10}$.}
\label{fig:control_landscape_sm}
\label{fig:full_hessian_spectra}
\end{figure*}

\subsection{Local landscape analysis}

The spectra reveal a high-fidelity landscape with a few stiff directions and an extended, nearly flat bulk [Fig.~\ref{fig:full_hessian_spectra}].
After 1000 Adam epochs, the controller still lies in a region with appreciable negative curvature.
L-BFGS refinement reduces the magnitude of the most negative eigenvalue from $0.362$ to $4.91\times10^{-3}$, a factor of about $74$.
The whole negative branch moves toward zero [Fig.~\ref{fig:full_hessian_spectra}(c)], showing that the refinement reaches a region much closer to local positive-semidefinite curvature.
Continuing Adam to 3000 epochs instead increases the most negative magnitude to $0.866$.
Together with its weak loss improvement, this places the Adam endpoint in a more strongly saddle-like region of the landscape.

The positive spectrum explains why the largest eigenvalue alone gives a misleading picture of refinement.
Its increase from $2.32\times10^3$ to $9.54\times10^3$ might suggest a uniformly sharper solution.
On the logarithmic spectral plot, however, the curves cross near rank 20: only the leading 20 positive eigenvalues are larger at the mixed endpoint, while the thousands of subsequent resolved eigenvalues are smaller [Fig.~\ref{fig:full_hessian_spectra}(d)].
Refinement thus combines steeper confinement in a small set of directions with a flatter bulk.
The coexistence of curvatures spanning many orders of magnitude supplies the geometric basis for the narrow-valley picture: motion along the soft directions and across the stiff directions requires very different step scales.
By using gradient changes to approximate this directional curvature, quasi-Newton updates provide distinct step scales for stiff and soft directions.

Starting L-BFGS directly from the initial guess lands in a much narrower and poorer valley.
Its largest eigenvalue reaches $2.95\times10^4$, about three times that of the mixed protocol, while its most negative eigenvalue remains $-0.0178$ and its loss is 5.6 times larger.
Adam pretraining therefore makes a consequential choice of starting region for the subsequent curvature-based refinement.
The combined protocol reaches both lower loss and weaker residual negative curvature than either single-optimizer run.

We can quantify the concentration into a few stiff modes by summing the positive eigenvalues.
At the mixed endpoint, the largest three carry $96.5\%$ of this sum, and their squares account for $99.93\%$ of $\sum_i\lambda_i^2=\|\nabla_\theta^2\mathcal L\|_{\mathrm F}^2$.
All four checkpoints also have about one third of their eigenvalues in the near-zero interval $|\lambda|\leq10^{-10}$ [Figs.~\ref{fig:full_hessian_spectra}(a) and \ref{fig:full_hessian_spectra}(b)].
Thus, the local quadratic loss response is dominated by very few combinations of network parameters.
This complements the PCA result in Fig.~\ref{fig:cross_size_generalization}: few waveform components describe cross-size variation, while few parameter combinations dominate local curvature.
Both point toward a reduced description in a few effective control degrees of freedom.

\section{Phase-space evolution}
\label{app:phase}
\begin{figure*}[!tp]
\includegraphics[width=\textwidth]{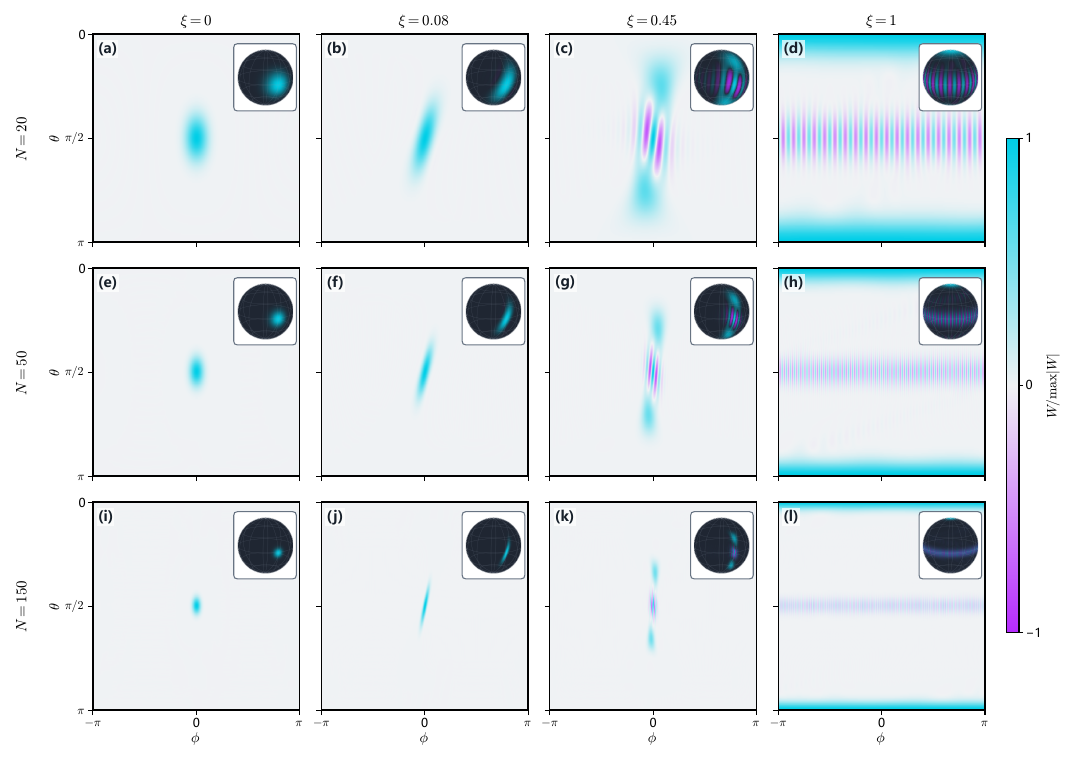}
\caption{(Color online) Spin-Wigner evolution across system sizes.
Rows correspond to $N=20,50,150$ and columns to $\xi=0,0.08,0.45,1$ from left to right.
Each map shows $W/\max|W|$ in the unwrapped coordinates $(\phi,\theta)$, with the maximum taken separately for each snapshot.
The north and south poles lie at the top and bottom edges, and the equator is at $\theta=\pi/2$.
Cyan and purple denote positive and negative values, respectively; insets show the corresponding distribution on the Bloch sphere.}
\label{fig:wigner_phase_space_evolution_sm}
\end{figure*}

To visualize collective spin states on the Bloch sphere, we use the spherical Wigner function $W(\theta,\phi)$ defined in the $(2j+1)$-dimensional symmetric Dicke space ($j=N/2$)~\cite{agarwal1981,dowling1994wigner}:
\begin{equation}
W(\theta,\phi)
=\sqrt{\frac{4\pi}{2j+1}}\sum_{k=0}^{2j}\sum_{q=-k}^{k}
\operatorname{Tr}\!\left(\rho\,T_{kq}^\dagger\right)Y_{kq}(\theta,\phi),
\label{eq:spin_wigner_definition_sm}
\end{equation}
where $Y_{kq}(\theta,\phi)$ are spherical harmonics and $T_{kq}$ are the spherical multipole operators with Dicke matrix elements
\begin{equation}
\bra{j,m}_z T_{kq}\ket{j,m'}_z
=\sqrt{\frac{2k+1}{2j+1}}\,C_{j,m';\,k,q}^{j,m},
\label{eq:multipole_matrix_elements_sm}
\end{equation}
given by the Clebsch--Gordan coefficients $C_{j,m';\,k,q}^{j,m}$ in the Condon--Shortley convention.
These operators obey $\operatorname{Tr}(T_{kq}^\dagger T_{k'q'})=\delta_{kk'}\delta_{qq'}$ and $T_{kq}^\dagger=(-1)^qT_{k,-q}$, which make $W$ real for a Hermitian density matrix.
We use the normalization $(2j+1)\int W\,d\Omega/(4\pi)=1$, where $d\Omega=\sin\theta\,d\theta\,d\phi$.
Here $\theta\in[0,\pi]$ is the polar angle measured from $+z$ and $\phi\in[-\pi,\pi]$ is the azimuth measured from $+x$ toward $+y$.

The propagation takes place in the even-parity basis of Appendix~\ref{app:model}.
To evaluate the Wigner function, we expand each propagated state in the full spin-$j$ Dicke basis:
\begin{equation}
{}_z\!\bra{j,\pm m}\psi_N(\xi)\rangle
=\frac{{}_+\!\bra{m}\psi_N(\xi)\rangle}{\sqrt{2}},
\qquad m>0.
\label{eq:wigner_parity_expansion_sm}
\end{equation}
For even $N$, the $m=0$ amplitude is unchanged.
We then form $\rho=\ket{\psi_N(\xi)}\bra{\psi_N(\xi)}$ and evaluate Eq.~\eqref{eq:spin_wigner_definition_sm} with all multipoles up to $k=N$.
The parity symmetry also appears directly on the sphere: a rotation by $\pi$ about $x$ gives $W(\pi-\theta,-\phi)=W(\theta,\phi)$.

We can now relate the two characteristic features of the target GHZ state to its populations and coherence.
The selection rule in Eq.~\eqref{eq:multipole_matrix_elements_sm} is $q=m-m'$.
The diagonal populations $\ket{j,\pm j}_z\bra{j,\pm j}_z$ therefore contribute only $q=0$ multipoles.
They give two azimuthally symmetric positive lobes at the north and south poles, whose angular widths scale as $N^{-1/2}$ for large $N$.
The coherence between the two poles has $m-m'=\pm2j$, so it occupies exclusively the highest multipoles $k=N$, $q=\pm N$.
For $\ket{\mathrm{GHZ}_z^+}$, its contribution is
\begin{equation}
\begin{aligned}
W_{\mathrm{coh}}(\theta,\phi)
&=\frac12\sqrt{\frac{4\pi}{N+1}}
\left[(-1)^N Y_{N,N}+Y_{N,-N}\right]\\
&=\frac{\sqrt{(2N+1)!/(N+1)}}{2^N N!}
(\sin\theta)^N\cos(N\phi).
\end{aligned}
\label{eq:ghz_wigner_coherence_sm}
\end{equation}
Near the equator, $(\sin\theta)^N\simeq\exp[-N(\theta-\pi/2)^2/2]$.
Thus the interference is confined to an equatorial belt of width proportional to $N^{-1/2}$, with azimuthal period $2\pi/N$ and $N$ full periods over $[-\pi,\pi]$.

Figure~\ref{fig:wigner_phase_space_evolution_sm} compares the unwrapped phase-space trajectories for $N=20$, $50$, and $150$.
All three system sizes follow the same three-stage sequence of critical stretching ($\xi\approx0.08$), nonadiabatic two-branch transport ($\xi\approx0.45$), and polar capture ($\xi=1$), while the polar wave packets become progressively narrower and the equatorial interference fringes denser with increasing $N$.

\section{Errors and decoherence}
\label{app:errors}

We perturb the waveform, duration, and supplied particle number separately to
measure the sensitivity of the trained controller.  A particle-number error
changes both the waveform and the duration, so we also compare their individual
and joint effects.  We hold the interaction scale $J$ fixed, as in
Eq.~\eqref{eq:lmg_dimensionless}.

\subsection{Control errors}

Let $\mathcal F_N^{(0)}$ denote the nominal GHZ fidelity and
$\mathcal F_N^{(\varepsilon)}$ the value after a perturbation.  We report the
fidelity loss
\begin{equation}
\Delta\mathcal F_N(\varepsilon)=\mathcal F_N^{(0)}-\mathcal F_N^{(\varepsilon)}.
\label{eq:error_fidelity_loss_sm}
\end{equation}
All perturbed trajectories are propagated independently with the same
parity-basis CF4--Chebyshev solver at $K=256$.  The first test applies
independent multiplicative Gaussian noise to the $P=257$ stored control
nodes,
\begin{equation}
\begin{gathered}
f_{N,n}^{(r)}(\sigma)
=\operatorname{clip}_{[0,1]}\!\left[
f_\theta(\xi_n,N)(1+\sigma z_{N,n}^{(r)})\right],
\\
 z_{N,n}^{(r)}\sim\mathcal N(0,1),
\end{gathered}
\label{eq:control_noise_model_sm}
\end{equation}
and linearly interpolates the result to the two CF4 nodes in each interval.
We use ten realizations for every $N=10,\ldots,2000$.
Here $\sigma$ denotes the relative noise strength before clipping.

The second test changes only the total duration,
\begin{equation}
T_{\delta}(N)=T(N)(1+\delta_T),
\label{eq:duration_error_model_sm}
\end{equation}
while retaining the control as a function of normalized time $\xi$.  We
scan both signs of $\delta_T$, because finishing too early and evolving for
too long need not be equivalent away from an exact fidelity maximum.

For the particle-number test, let $N_s$ be the size supplied to the
controller and $N_t$ the actual size of the system, with
$\delta_N=(N_t-N_s)/N_s$.
If the estimate is wrong, the implemented protocol is
$f_\theta(\xi,N_s)$ applied for $T(N_s)$, while the Hamiltonian and target
state belong to $N_t$.  To separate the two consequences of this error, we
evaluate the four combinations in Table~\ref{tab:particle_number_tests}.
All four fidelities are overlaps with $\ket{\mathrm{GHZ}_{z,N_t}^{+}}$ after
evolution in the actual $N_t$-particle system. Thus, $\mathcal F_{\rm ww}$ describes
the full particle-number mismatch, while $\mathcal F_{\rm wc}$ and $\mathcal F_{\rm cw}$
isolate its shape and duration contributions. We measure each loss relative to the correctly
specified target-size protocol; for example,
$\Delta\mathcal F_{\rm wc}=\mathcal F_{\rm cc}-\mathcal F_{\rm wc}$.  The symmetric offsets
$\delta_N=\pm0.01,\pm0.05,\pm0.10$ are evaluated for
$N_s=100,200,500,1000,1500$.
We also perform a dense scan in which $N_s=150$ and
$N_t=100,\ldots,200$.

\begin{table}[!htbp]
\centering
\caption{Particle-number mismatch tests. The first subscript refers to the waveform and the second to the duration, with c and w denoting correct and wrong inputs. Every trajectory uses the actual particle number $N_t$ in its Hamiltonian and target state.}
\label{tab:particle_number_tests}
\begin{tabular}{lcc}
\toprule
Duration & $f_\theta(\xi,N_t)$ & $f_\theta(\xi,N_s)$\\
\midrule
$T(N_t)$ & $\mathcal F_{\rm cc}$: nominal & $\mathcal F_{\rm wc}$: shape only\\
$T(N_s)$ & $\mathcal F_{\rm cw}$: duration only & $\mathcal F_{\rm ww}$: joint mismatch\\
\bottomrule
\end{tabular}
\end{table}

When $N_s<N_t$, the supplied duration $T(N_s)$ is shorter than the
nominal duration $T(N_t)$. The waveform for the smaller system also
leaves the near-critical region earlier
[Fig.~\ref{fig:training_performance}(b)], promoting the initial spreading
toward the poles, while the shorter duration reduces the time available for
the evolution. For $N_s>N_t$, a later departure from the near-critical
region is paired with a longer duration.
The compensation occurs in the final state: waveform and duration
errors induce partially opposite changes in the complex amplitudes
outside the target Dicke pair. Their combination reduces the population
left in these unwanted components and restores part of the GHZ fidelity.
Quantitatively, we compare the joint loss with the sum of the two isolated
losses through the interaction contrast
\begin{equation}
\Delta\mathcal F_{\rm int}
=\Delta\mathcal F_{\rm ww}-\Delta\mathcal F_{\rm wc}-\Delta\mathcal F_{\rm cw}.
\label{eq:particle_number_interaction_sm}
\end{equation}
Its mean is negative at every tested mismatch amplitude, reaching
$-3.10\times10^{-2}$ at $|\delta_N|=0.05$.

The fits in Fig.~\ref{fig:experimental_error_sensitivity_sm} use $\sigma\leq0.003$ for waveform noise and $|\delta_T|\leq0.01$ for timing errors.
For the number-error fits we first average opposite signs at each source size and then average over the five source sizes.
The resulting exponents are $2.00$, $1.97$, and $1.95$ for shape-only, time-only, and joint mismatch.
The plotted ranges describe variation across source sizes.

\subsection{Collective decoherence}
\label{app:collective_decoherence}

We also evaluate how much metrological sensitivity survives when the preparation
itself is dissipative. Cavity-mediated spin exchange provides an effective OAT
interaction together with collective photon emission~\cite{norcia2018}.
We supplement this decay channel with common-mode frequency noise, represented
by collective dephasing. With $\hbar=1$, the master equation is
\begin{equation}
\begin{gathered}
\frac{d\rho_N}{dt}
=-i[H_N(t),\rho_N]
+\Gamma_{\rm c}\mathcal D[S_-]\rho_N
+\gamma_\phi\mathcal D[S_z]\rho_N,
\\
\mathcal D[L]\rho=L\rho L^\dagger-\frac12\{L^\dagger L,\rho\},
\end{gathered}
\label{eq:collective_master}
\end{equation}
where $S_-=S_x-iS_y$ and $H_N(t)=-\chi S_z^2-\Omega(t)S_x$, with
$\chi=J/N>0$.
We scan the two channels separately, setting the other rate to zero.
The convention for $\Gamma_{\rm c}$ agrees with the homogeneous-coupling
limit of the dissipator in Ref.~\cite{norcia2018}.
Collective dephasing follows, for example, from a zero-mean classical detuning
$\delta\omega(t)S_z$ with
$\langle\delta\omega(t)\delta\omega(t')\rangle=\gamma_\phi\delta(t-t')$.

All three protocols in Fig.~\ref{fig:collective_decoherence} use $N=150$ and
the same interaction strength $\chi$.
ANOC starts from the $+x$ coherent state and uses the trained waveform at
$\chi t_f=4.7N^{-2/3}=0.1665$.
FAQUAD-1 uses the cubic schedule from Appendix~\ref{app:time}
($f_i=10\to0$ from the exact even-parity ground state, with initial-state
preparation cost excluded), evaluated at its $N=150$ threshold duration
$\chi t_f=T_{\mathrm{FAQUAD}}(150)/N=0.5114$.
OAT starts from the $+x$ coherent state, sets $\Omega=0$, and evolves until
$\chi t_f=\pi/2$, producing an equatorial cat.
We keep these waveforms and durations fixed throughout the noise scans.

For each mixed final state, we compute the directional QFI using
Eq.~\eqref{eq:mixed_qfi_collective} in Appendix~\ref{app:qfi} and maximize
it over the collective-spin axis.
The maximization is a $3\times3$ real symmetric eigenvalue problem.
It lets us compare the metrological resources of polar and equatorial cats
on their respective optimal axes. The plotted quantity is the normalized
mixed-state QFI, $F_Q/N^2$.

We propagate the density matrix in the full $(N+1)$-dimensional symmetric
Dicke space, retaining both parity sectors. Collective jumps preserve total
spin but can transfer weight between the parity sectors.
A banded implementation of Eq.~\eqref{eq:collective_master} is integrated with
an adaptive eighth-order Runge--Kutta solver, using relative and absolute
tolerances $2\times10^{-9}$ and $2\times10^{-12}$, with tighter-tolerance
checks confirming convergence of $F_Q/N^2$ to within $10^{-8}$.

The orientation dependence in Fig.~\ref{fig:collective_decoherence} follows from how the bath couples to
the cat branches. Collective dephasing damps a Dicke matrix element according to
\begin{equation}
\left.\frac{d\rho_{mm'}}{dt}\right|_\phi
=-\frac{\gamma_\phi}{2}(m-m')^2\rho_{mm'}.
\label{eq:dicke_dephasing_rate}
\end{equation}
The polar coherence $\rho_{j,-j}$ thus decays at the enhanced rate
$\gamma_\phi N^2/2$. During preparation, the accumulated damage depends on
both the duration and the separation of the populated spin components.
A faster route to the same polar target reduces the time available for
this macroscopic coherence to dephase, explaining ANOC's higher retained
QFI compared with FAQUAD.

For OAT with collective dephasing, the two generators commute and each Dicke
matrix element can be propagated exactly as
\begin{equation}
\begin{aligned}
\rho_{mm'}(t)
={}&\rho_{mm'}(0)\exp\!\Bigl[i\chi t(m^2-m'^2)\\
&\qquad\qquad-\frac{\gamma_\phi t}{2}(m-m')^2\Bigr].
\end{aligned}
\label{eq:oat_dephasing_exact}
\end{equation}
This solution also describes a random collective $z$ rotation before or
after the unitary preparation. In each rotated equatorial cat, the two
branches turn together with their relative phase intact. Averaging over
these rotations spreads the cat's azimuth and reduces directional
information, while leaving a high optimal-axis QFI over the noise range in
Fig.~\ref{fig:collective_decoherence}(b).

Collective emission has a different geometric dependence. For a pure state,
the instantaneous purity loss due to this channel is
\begin{equation}
\left.\frac{d\,\operatorname{Tr}\rho_N^2}{dt}\right|_{\rm c}
=-2\Gamma_{\rm c}
\left(\langle S_+S_-\rangle-|\langle S_-\rangle|^2\right).
\label{eq:collective_decay_purity}
\end{equation}
Both ideal polar and equatorial GHZ states have $\langle S_-\rangle=0$.
Their emission rates are distinguished by $\langle S_+S_-\rangle$:
it equals $N/2$ for a polar cat and $N(N+1)/4$ for an equatorial cat
when $N>2$.
At $f=0$, the polar coherence obeys
$\left.\dot\rho_{j,-j}\right|_{\rm c}=-\Gamma_{\rm c}N\rho_{j,-j}/2$.
Equatorial cats therefore undergo an $\mathcal O(N^2)$ superradiant loss
of purity, while polar cats experience $\mathcal O(N)$ radiative decay.
The same polar orientation that exposes ANOC and FAQUAD to enhanced
dephasing protects them from the much faster radiative collapse of OAT.

\FloatBarrier
\bibliography{references}
\end{document}